\newlength{\intwidth}

\documentclass{jfm}

\usepackage{amssymb}

\usepackage{array}
\usepackage{amsmath}
\usepackage{latexsym}
\usepackage{bezier}
\usepackage{psfrag,graphicx}
\usepackage{bm}
\usepackage{float}
\usepackage{multirow}
\usepackage{mathrsfs}
\usepackage{color}
\usepackage{enumerate}
\usepackage{natbib}
\usepackage{nicefrac}
\usepackage{subfigure}
\usepackage[colorlinks, citecolor=blue]{hyperref}

\newcommand{\ie}{i.e.\ }
\newcommand\NavSto{Navier--Stokes}
\newcommand\TS{Tollmein--Schlichting}
\newcommand\HP{Hagen--Poiseuille}
\newcommand\NR{Newton--Raphson}

\newcommand\cd{\mathrm{d}}

\newcommand\ce{\mathrm{e}}
\newcommand\ci{\mathrm{i}}

\graphicspath{{figures/}}

\begin{document}

%\title[Transition in corrugated pipe flows]{Transition to steady nonlinear states and turbulence in corrugated pipe flows}

\title[Nonlinear coherent structures in axially corrugated pipe flows]{Nonlinear coherent structures in axially corrugated pipe flows}

\author{
  Xuerao He,\aff{1}
  Kengo Deguchi,\aff{1}
  \and Hugh M. Blackburn\aff{2}
}
\shortauthor{He, Deguchi \& Blackburn}

\affiliation{
   \aff{1} School of Mathematics, Monash University, Clayton, VIC 3800, Australia\\[\affilskip]
   \aff{2} Department of Mechanical and Aerospace Engineering, Monash University, Clayton, VIC 3800, Australia
}

\maketitle

\begin{abstract}
%\textcolor{red}{[Hugh, feel free to drop any comments, e.q. this or that parts are difficult to follow]} 
This work investigates nonlinear three-dimensional coherent flow structures emerging in axisymmetric corrugated pipes.
Non-axisymmetric linear instabilities are known to exist at {relatively small} corrugation amplitudes. 
{Our analysis shows that the neutral stability curves exhibit low-Reynolds-number turning points and upper boundaries whereby further increase in wall corrugation amplitude brings about linear stability.}
%From the neutral points, bifurcating 
{Within the linearly unstable parameter range, steady streak-type finite amplitude solutions are computed} using three methods: direct numerical simulations (DNS), an asymptotic preserving reduction (APR), and a large Reynolds number asymptotic analysis. 
The APR provides an intermediate level reduction that retains selected higher order terms to achieve a favourable balance between computational cost and accuracy. 
DNS show that steady solutions are stable near the bifurcation points, while further into the unstable region, the instability saturates into chaotic flow. 
The APR provides rapid estimates of the flow rate for steady solutions at sufficiently small corrugation amplitudes. 
We also attempted to continue a solution branch from a travelling wave solution found in the smooth pipe limit. An extended version of the APR is employed to account for waves induced by streak instability and wall undulation. The presence of two waves transforms the travelling wave solution into a time-periodic solution. 
Both the steady and time-periodic 
solutions we identified may act as fundamental building blocks for scrutinising complex transition scenarios through dynamical systems theory.
%
%\hugh{For unstable azimuthal wavenumbers studied here, our analysis further shows that the neutral stability curves exhibit low-Reynolds-number turning points and upper boundaries whereby further increase in wall corrugation amplitude brings about linear stability.}
%
%Editor .. Daniel C or Yongyun

\end{abstract}

%%%%%%%%%%%%%%%%%%%%%%%%%%%%%%%%%%%%%%%%%%%%%%%%%%%%%%%%%%%%%%%%%%%%%%%%%%%%%%%%%%%%%
\section{Introduction}
\label{sec.intro}

Understanding how the flow rate in a pipe depends on its wall conditions has long been a key challenge in fluid mechanics.
Many hydraulic engineering designs use the well-known Moody chart \citep{moody1944}, which builds on the pioneering studies of \cite{nik33,pigott1933,colebrook1937,colebrook1939}, and \cite{rouse1942}. 
Nevertheless, the chart provides only a coarse-grained representation of many important aspects of the problem. 
In particular, the influence of specific roughness geometries on the transition to turbulence and the associated coherent structures remains largely unexplored.

%--- subcritical, ECS ----
When the roughness is sufficiently small, the transition scenario is expected to be subcritical, as in a smooth-walled pipe \citep{cerbus2024}. 
In this scenario, the laminar base flow is linearly stable, but transition to turbulence can occur when finite-amplitude perturbations are introduced; see the recent review paper by \cite{avila2023}. 
Theoretical understanding of the smooth-pipe problem has advanced through the study of exact coherent structures (ECS), \eg travelling waves and time-periodic solutions of the governing equations \citep{faisst2003,wedin2004exact,hof2004,pringle2007,pringle2009}. These solutions are typically unstable, but dynamical systems theory provides a way to connect them to the transition to turbulence and the dynamics of turbulence itself \citep{kerswell2005recent,eckhardt2007,kawahara2012,suri2020,page2024,wang2025}. 
%[add Suri et al. 2020 PRL064501, Page et al. 2024PNASe2320007121]
%Pringle \& Kerswell (2007), M1 in Pringle et al. (2009).

%------ axisym roughness ----
On the other hand, increasing the roughness amplitude may lead to an abrupt change in the transition scenario when a linear instability emerges. 
A relatively well studied class of roughness consists of axisymmetric pipe wall corrugations, which are the focii of this study. 
\cite{2011Stability} conducted 
a linear stability analysis of axisymmetric laminar base flow, revealing that non-axisymmetric perturbations are more dangerous than axisymmetric ones studied by \cite{lahbabi1986} and  \cite{cotrell2008}. 
The non-axisymmetry of the instability arises from streak-like  perturbations, analogous to those observed in wavy wall channel flow by \cite{floryan2003,floryan2005}. 
The underlying mechanism responsible for the emergence of streak-like perturbations was later elucidated by  \cite{hall2020} through a matched asymptotic expansion valid at large Reynolds number $Re$. 

\cite{he2026streaky} extended
the neutral curve obtained by \cite{2011Stability} to higher $Re$ and confirmed that its trend is well described by the theory of \cite{2021Poiseuille}, which extended the asymptotic analysis of \cite{hall2020} to pipe geometry.  
However, the predictive accuracy of the latter theory is mediocre, as it drops terms of relative order $1/(\ln Re)$, which are not so small over the practically relevant range of Reynolds numbers. 
\cite{he2026streaky} thus developed asymptotic-preserving reduction (APR) that retains some higher order terms to improve accuracy. 
Although computation is necessary, the computational cost of APR is significantly lower than that of a full stability analysis.

%------ nonlinear, aim of paper ----

One of the principal aims of the present work is to extend the APR to incorporate nonlinear effects, which are essential to estimating the flow rate. 
Although a few direct numerical simulation (DNS) studies have been conducted \citep{boc2007,saha2015,he2026Asymmetric}, a systematic parameter study of nonlinear coherent structures has not yet been undertaken, nor has their connection to linear instability been explored.  Our motivation for developing a nonlinear version of the APR is its potential to facilitate such a study.

Key findings of previous DNS studies {conducted for corrugated pipes} are as follows:
\begin{itemize}
\item \cite{boc2007,saha2015} examined the relationship between drag and flow rate at {laminar,} transitional and turbulent Reynolds numbers, ${Re}_\tau \le 314$. 
For relatively small wall undulation amplitudes, {and an axial wavenumber very similar to that which we employ in the present study, friction factors in turbulent flow agreed} well with Nikuradse's data. 
\item \cite{he2026Asymmetric} performed DNS at lower $Re$ and found that an anomalous chaotic attractor characterised by a strongly asymmetric mean flow emerged alongside regular turbulence. Steady three-dimensional ECS were found to underpin the asymmetric state and the transition to it.
\end{itemize}
\vspace{2mm}
The latter work suggests that the first step towards understanding complicated transition processes is to perform a systematic bifurcation analysis of ECS originating from the linear critical points.

At large $Re$, some ECS can be described using a nonlinear matched asymptotic expansion known as vortex-wave interaction theory. 
In their seminal paper, \cite{hall1991} formulated three types of interaction:  
(i) vortex/Rayleigh-wave interaction, 
(ii) wide-vortex/TS-wave interaction, 
and (iii) square-vortex/TS-wave interaction, where TS stands for `\TS'. 
The first type of interaction is analogous to the self-sustaining process proposed by \cite{waleffe1997}, where an inviscid wave generated by streak instability produces Reynolds stresses that support the streamwise vortices (rolls), which in turn reinforce the streaks through the lift-up mechanism.
Most vortex--wave interactions identified in ECS of various subcritical shear flows 
over the past decade or so belong to this type \citep[\eg][]{wang2007,hall2010,deguchi2014free,deguchi2014,gibson2014,ozcakir2016,bdh21,song2025three} %\textcolor{red}{[change deguchi2014canonical to freestream one].} 
The second type emerges when a pair of oblique TS waves interact, and its first confirmation in ECS is due to \cite{dempsey2016}. 
The third type has not been studied extensively for smooth wall shear flows because the reduced system does not admit trivial solutions \citep{walton1996}. However, as \cite{hall2022} noted, type-(iii) interaction is most relevant to linear instabilities that arise when the wall boundary conditions involve forcing.

In  \cite{hall2022}, 
wall transpiration and wall undulation are both considered as sources of forcing. In pipe geometry, \cite{ozcakir2022} solved the nonlinear problem for the former case, while the present work tackles the latter.
The leading order asymptotic problem we solve is a natural nonlinear extension of the linear theory developed by \cite{2021Poiseuille} and forms the basis of the APR computations. 

We also investigate how wall undulations influence the ECS found in smooth pipes. 
APR for vortex/Rayleigh-wave interaction is well established 
\citep{blackburn2013,deguchi2014,Deguchi_Hall_2016,song2025three}. The effect of wall undulations can be incorporated by adding a wall-induced wave component. 
The two waves in the problem interact only through the roll--streak component in a quasi-linear manner, much as in the recent work of \cite{song2026multiscale}.

We begin our analysis by formulating the problem in \S\,\ref{sec.form}.
In \S\,\ref{sec.numer}, we study the onset of instability and nonlinear states without making approximations.
Section~\ref{sec.deriv} is devoted to theoretical analysis. 
The nonlinear APR system is first derived, and then further reduced through matched asymptotic expansion to obtain a fully reduced leading order system.
Numerical methods for solving the reduced systems will also be presented. 
Section~\ref{sec.reduce} discusses 
numerical results from both APR and the leading order systems and compares them with DNS results. 
In the same section, the effect of wavy walls on a vortex/Rayleigh wave interaction type solution is studied. 
Finally, in \S\,\ref{sec.concl}, we draw conclusions. 

%Walton 1996: On the non‐existence of periodic neutral‐wave solutions to a complex‐valued periodic differential equation

%Hall (2022) showed that the linear stability problem in the presence of travelling wave type boundary forcing can be derived most easily by linearising the square-vortex/TS-wave interaction system. 
%The forcing introduces additional terms that allow the nonlinear reduced system to admit non-trivial solutions (Ozcakir, Hall \& Blackburn 2022). 
%However, for the stationary roughness considered in 
%Hall \& Ozcakir (2021), the corresponding nonlinear system has neither been derived nor solved. 

%%%%%%%%%%%%%%%%%%%%%%%%%%%%%%%%%%%%%%%%%%%%%%%%%%%%%%%%%%%%%%%%%%%%%%%%%%%%%%%%
\section{Formulation of the problem}
\label{sec.form}

\begin{figure}
    \centering
    \includegraphics[width=0.6\linewidth]{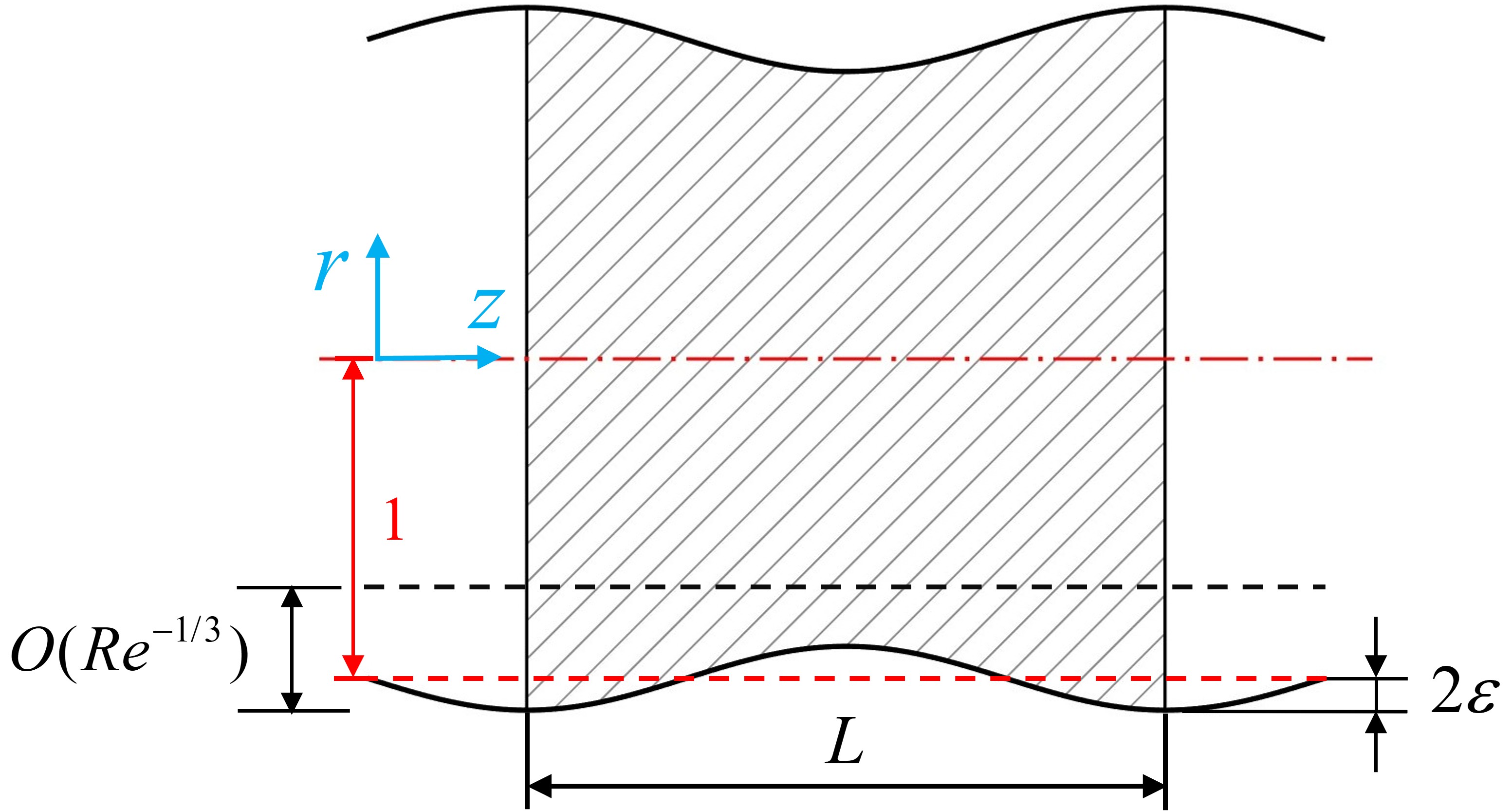}
    \caption{Schematic of an axially corrugated pipe. The hatched region indicates the computational domain. %[there is a small mismatch in the domain and L] %[Use red for centreline, lower dashed, label 1 and corresponding double headed arrow]%[dotted line at $r=1$][$2\epsilon$, not $\epsilon$]
    }
    \label{fig:sketch}
\end{figure}

Consider an incompressible fluid of dynamic viscosity $\mu^*$ and density $\rho^*$ flowing through a pipe with axial corrugation (figure~\ref{fig:sketch}). We employ cylindrical coordinates $(r,\theta,z)$, with corresponding unit vectors  $\mathbf{e}_r$, $\mathbf{e}_{\theta}$, and $\mathbf{e}_z$. The velocity $\bm{u}=[u,v,w]=u\mathbf{e}_r+v\mathbf{e}_{\theta}+w\mathbf{e}_z$ and kinematic pressure {$P$} of the fluid are governed by the non-dimensional \NavSto\ equations
{
\begin{subequations}\label{goveq}
	\begin{eqnarray}
		\partial \bm{u}_t + \bm{u\cdot\nabla u} = -\nabla P + Re^{-1}\nabla^2 \bm{u}
        %+4 Re^{-1} \mathbf{e}_z
        ,\label{eq.non1} \\
		\bm{\nabla\cdot u} = 0.
	\end{eqnarray}
\end{subequations}
}
%The last term in \eqref{eq.non1} represents a constant pressure gradient or body force driving the flow. 
The domain of consideration is the region enclosed by a sinusoidal pipe wall at
\begin{eqnarray}
r=R(z)=1+2\epsilon \cos(2\upi z/L).
\end{eqnarray}
The wall shape has two parameters: the wavelength $L$ and amplitude $2\epsilon$ of the wall undulation; a factor of two is introduced to reduce the complexity of the equations presented in \S\,\ref{sec.deriv}.
Following \cite{2011Stability}, all the numerical computations in this work use $L=1$, \ie the axial wavenumber of the corrugations $\alpha=2\upi$. 
%However, when considering the theoretical analysis, we retain a general $L$.
For simplicity, the same axial periodicity $L$ is imposed on $\bm{u}$ and {$p\equiv P+4z/Re$.
The non-periodic term in the pressure decomposition describes a constant pressure gradient driving the flow.}
%The differences between the present problem setup and those of previous studies are discussed in section 3. 
%For velocity $\bm{u}=(u,v,w)$ and pressure $p$, we impose periodicity in $z$.  

The formulation above implies that we have chosen the dimensional mean radius $R^*_0$ as the length scale and defined the velocity scale as $U^*=(\Delta p^*/L^*)R^{*2}_0/(4\mu^*)$, based on the axial pressure gradient $\Delta p^*/L^*$. 
Hence our Reynolds number is $Re=\rho^*U^*R^*_0/\mu^*$; {we note that by construction, $Re\equiv Re_\tau^2/2$, where $Re_\tau$ is based on the friction velocity $u^*_\tau=[\Delta p^*R^*_0/(2\rho^*L^*)]^{1/2}$ and $R_0^*$}.
The non-dimensional time variable $t$ is scaled by $R^*_0/U^*$.

In the absence of wall waviness (\ie $\epsilon=0$), the well-known laminar \HP\ solution $(u,v,w)=(0,0,1-r^2)$ satisfies the system. Even for $\epsilon>0$, a steady axisymmetric solution exists; this is referred to as the base flow. 
The deviation from the base flow can be measured by the amplitude 
\begin{eqnarray}
A(t)=\left(\sum_{m=1}^M  E_m \right )^{1/2}
\end{eqnarray}
based on the modal energies
\begin{eqnarray}
E_m=\textstyle\int_0^L  \int_0^R \thalf \widehat{\bm{u}}_m\bm{\cdot}\widehat{\bm{u}}_m^* \,r\,\cd r  \cd z \Big/ \int_0^L  \int_0^R r\,\cd r  \cd z.\label{energy}
\end{eqnarray}
Here, we assume that the flow field admits a Fourier expansion of the form $\bm{u}=\sum_{m=-M}^M\widehat{\bm{u}}_m\ce^{\ci m\theta}$ with the maximum retained mode $M$. Another, more practically important measure, is the flux. Thus we also record 
\begin{eqnarray}
\Delta Q(t)=\textstyle0.5-\int^{2\upi}_0\int^R_0 w r\cd r\cd\theta \Big/ \int^{2\upi}_0\int^R_0 r\cd r\cd\theta,\label{deltaQ}
\end{eqnarray}
where the last term is the bulk velocity, which is 0.5 for laminar \HP\ flow. 
{At a fixed pressure gradient, increasing wall corrugation amplitude always enhances 
the flow rate reduction \citep[see also][]{boc2007,saha2015}. }

%\textcolor{red}{[Need to put some description of Semtex]}

DNS and linear stability analyses are carried out using Semtex \citep{blackburn2019semtex,bbs08}. The code uses spectral elements in the axial--radial plane and a Fourier expansion in the azimuthal direction. For most of the computations, the mesh comprises 10 elements in the axial direction and 14 in the radial direction, with additional clustering near the pipe wall to better resolve the flow structure there. 
A polynomial order of 7 is adopted within each element. 
Over $\theta \in [0,2\pi]$, up to $M=31$ %\textcolor{red}{[is this ok?][yes]} 
Fourier modes are retained.
For high Reynolds numbers ($Re=5\times10^4, 10^5$), the radial resolution is increased to 17 elements to ensure adequate spatial resolution.

%[do you have measurement of flux or $C_f$]

%%%%%%%%%%%%%%%%%%%%%%%%%%%%%%%%%%%%%%%%%%%%%%%%%%%%%%%%%%%%%%%%%%%%%%%%%%%%%%%
\section{Numerical results for the full governing equations}
\label{sec.numer}

We first examine linear stability analysis in \S\,\ref{sec.lsa}, 
and then perform DNS near the onset of linear instability in \S\,\ref{sec.dns}. 

%===================================================================================
\subsection{Linear stability analysis}
\label{sec.lsa}

\begin{figure}
    \centering
    \includegraphics[width=0.8\linewidth]{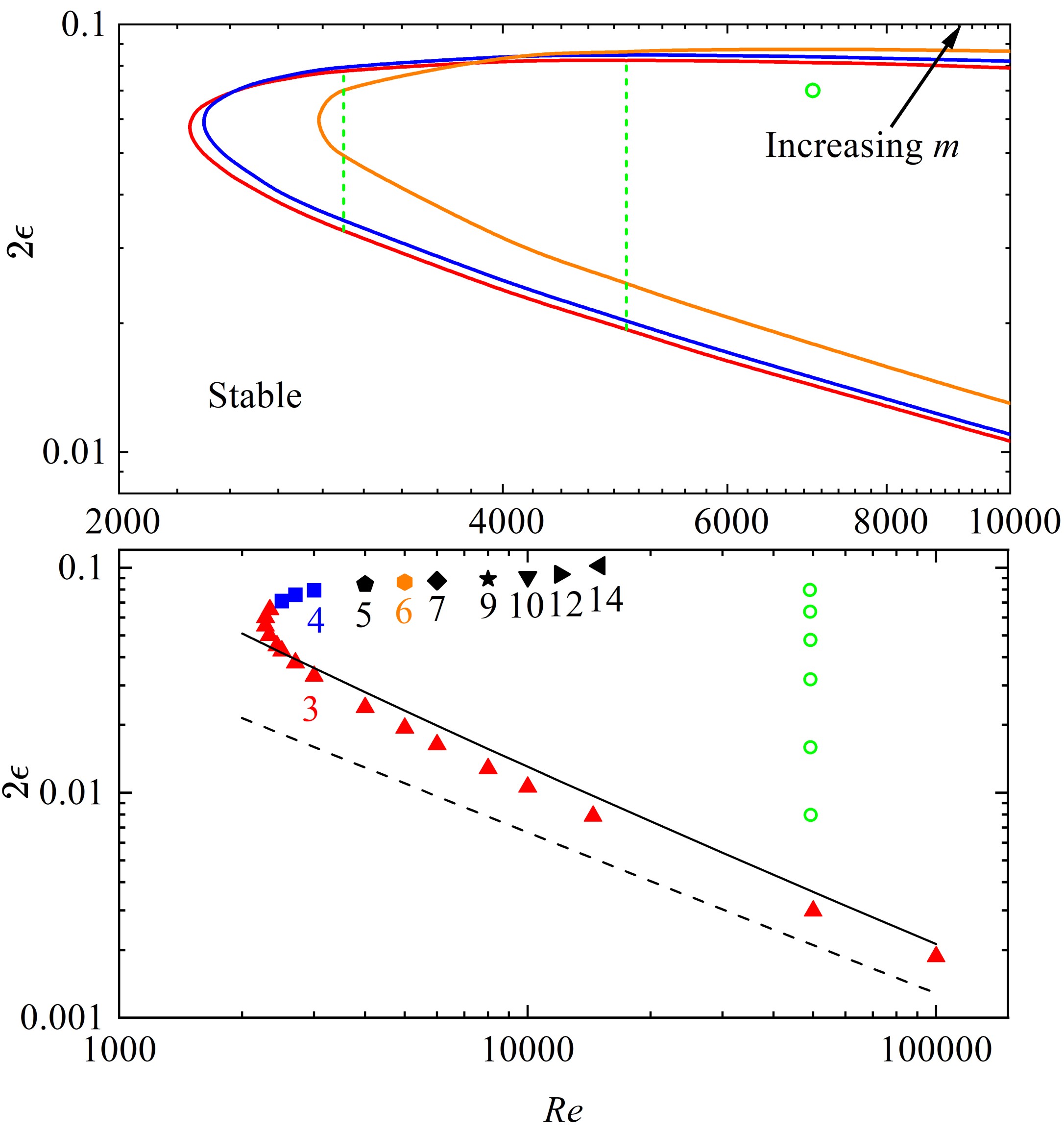}
     \put(-305,320){(\textit{a})}
      \put(-305,160){(\textit{b})}
    \caption{
    Summary of the linear stability analysis of the base flow and the parameters used in the DNS studies. (\textit{a}) Red, blue, and orange curves represent the neutral curves for azimuthal modes $m=3$, 4, and 6, respectively. The open green circle indicates the parameter used in \cite{he2026Asymmetric}. The green vertical dashed lines correspond to the parameters used in \S\,\ref{sec.dns}. (\textit{b}) Filled symbols are the neutral points for the most dangerous $m$, as numbered. The open green circles are the parameters used in \cite{boc2007,saha2015} (for which axial corrugation wavenumber $\alpha=7.5$, and only the highest Reynolds number used is shown). The black dashed line is the prediction by the asymptotic analysis of \cite{2021Poiseuille}. The black solid line is the APR result of \cite{he2026streaky}.
    %[In Saha's paper h/D should equal to our $2\epsilon$?][yes]. 
    %
%    (\textit{a}) Neutral stability curve at $N=3$ (black triangle), $N=4$ (blue square) and $N=6$ (magenta hexagon).  Olive points represent 1 unit 3D study parameters, and green points are for long pipe simulations. Black solid and dashed curves represent the results obtained by asymptotic and APR method, respectively. (\textit{b}) Envelope of neutral stability curve. The number denotes the optimal azimuthal wave number. 
    %[in (\textit{a}) use lines for 3,4,6][where are Saha's DNS][At bulk Reynolds $Re_b\approx10000$][orange line shows Saha's parameter][panel a you need to plot black dashed at front]
    %[magenta to orange][change 6 for orange, use the same colour for labels]
    %[Green open for DNS][5-14, filled]
    %[green dashed in panel a]
    }
    \label{fig:neutralcurve}
\end{figure}

\begin{figure}
	\centering
    \subfigure{\label{fig.5e3N3Neu}
    \includegraphics[height=4.5cm]{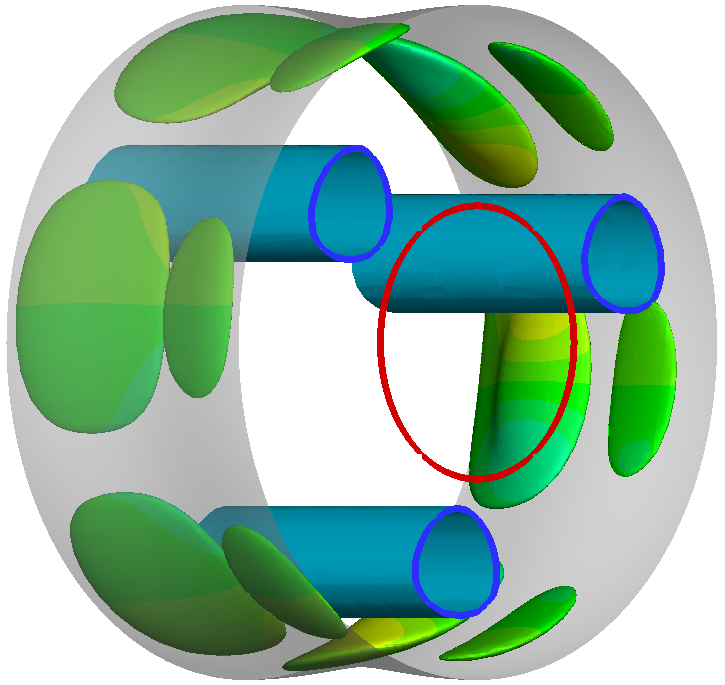}}
    \put(-135,110){(\textit{a})}
        \hspace{20pt}
    \subfigure{\label{fig.5e3N6Neu}
    \includegraphics[height=4.5cm]{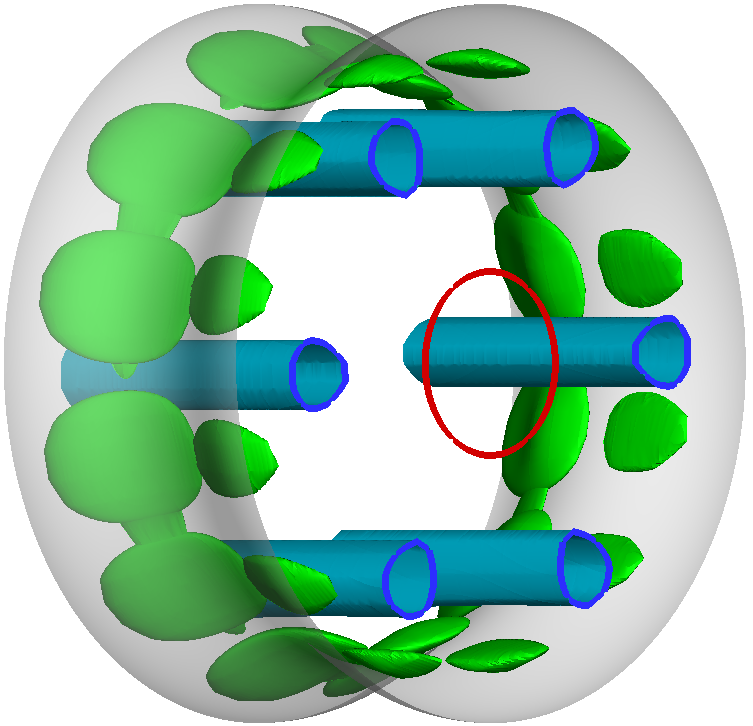}}
    \put(-135,110){(\textit{b})}
	\caption{Neutral perturbation flow field at $Re=5000$. The eigenfunctions are normalised so that $|\tilde{w}|$ attains a maximum value of 1 within the domain.
    %\textcolor{red}{[how did you normalise the eigenfunction][normalised by $\tilde{w}_{max}$]}
 The green and light blue surfaces indicate constant values of $|v|$ and $\tilde{w}$, respectively. The blue and red contours on the front plane represent $\tilde{w}$ = 0.7, and $w=0.8$, respectively. (\textit{a}) Lower neutral point at $2\epsilon=0.01934$, $m=3$. The green surfaces indicate $|v|=0.012$.  (\textit{b}) Upper neutral point at $2\epsilon=0.8624$, $m=6$. The green surfaces indicate $|v|=0.04$.
 %\textcolor{red}{[just to confirm, when you plot w, only the base flow is used. correct?][no it's total][only use base flow, perturbation has zero amplitude][changed]}
 %[try w=0.8 to avoid overlap][use the same line style for blue and red contours][why blue contours in (\textit{a}) blighter than (\textit{b})]%[also plot w=0.7 by red contour, this is just a circle] 
%    (\textit{a}) The other parameters are $2\epsilon=0.01934$, $m=3$. The blue isosurfaces correspond to $|w -\bar w|$ = 0.7, while the green ones represent $|v|$ = 0.012. (\textit{b}) The other parameters are  $2\epsilon=0.8624$, $m=3$. The blue isosurfaces correspond to $|w -\bar w|$ = 0.7, while the green ones represent $|v|$ = 0.04. [we need to tune this fig][Is this perspective better? trying to solve the wall overlap problem]
%[For isosurface |v|, a is 0.012, b is 0.04.]
}
    \label{fig.efunction}
\end{figure}

Solving the linearised \NavSto\ equations around the axisymmetric base flow yields eigenvalues corresponding to the complex growth rates of infinitesimal perturbations.
All the leading eigenvalues we detected have zero frequency. 
The solid curves in figure~\ref{fig:neutralcurve}\,(\textit{a}) show the neutral curves for azimuthal wavenumbers $m=3$, 4, and 6. 
As observed by \cite{2011Stability} and \cite{he2026streaky}, $m=3$ is the most dangerous mode when the corrugation amplitude is small. 
{We note that for each $m$ the neutral stability curve has a lower bound Reynolds number and turning point near {$Re\approx 2500$.}
%$Re=\text{O}(2500)$. 
Somewhat surprisingly, along the upper parts of the curves, we observe stabilisation for $2\epsilon \gtrsim 0.1$.}
%The stability of flows with large amplitude wall undulations, on the other hand, has not been studied in detail. 

In figure~\ref{fig:neutralcurve}\,(\textit{b}), neutral points (filled symbols) are plotted over a wider parameter range. Here, we choose $m$ to  maximise the growth rate. 
The large-$Re$ behaviour of the lower neutral curve is reasonably well captured by the black dashed line, which corresponds to the asymptotic analysis of 
\cite{2021Poiseuille}. 
This line has an elegant closed form, which links the combined parameter
\begin{eqnarray}
\mathscr{R}= \epsilon^2 Re^{4/3}\ln Re\label{RRR}
\end{eqnarray}
with the function 
\begin{eqnarray}
\mathscr{R}=\frac{(\alpha^2+m^2)(m+1)(m+2)}{2^{1/3}5m^2\alpha^{4/3}\mathscr{A}^2},\label{RRRR}
\end{eqnarray}
where $\alpha=2\pi/L$, $\mathscr{A}=(\cd\text{Ai}(x)/\cd x)|_{x=0}\approx 0.2588194$, and Ai is the Airy function. 
%[need to fix A in the subsequent sections]
$\mathscr{R}$ attains its minimum value at $m=3$ and $L\approx 1.48$. 
Our choice of the corrugation wavelength $L=1$ is hence close to the optimal geometry for triggering instability. 
However, note that at $L=1$, the values of $\mathscr{R}$ for $m=3$ and 4 are very close, with the latter being slightly smaller. 
On the other hand, the APR of \cite{he2026streaky} correctly predicts that the $m=3$ mode emerges first. 
%In the figure, we use $m=3$. 
In fact, in figure~\ref{fig:neutralcurve}\,(\textit{b}), 
the APR result depicted by the black solid line provides a better prediction than the asymptotic result. 

Along the upper neutral curve, the preference for larger $m$ values as $Re$ increases is clearly seen in figure~\ref{fig:neutralcurve}\,(\textit{b}). 
There are currently no {analytically based} predictive tools for this branch. 
Figure~\ref{fig.efunction} compares the flow fields of the  neutral perturbations at the lower and upper neutral points.
Apart from the difference in azimuthal wavenumber, the flow structures shown in the two panels are qualitatively similar.
The streamwise velocity in the bulk region is almost independent in the flow direction. 
The streak structure can be seen in the azimuthal fluctuations of the streamwise velocity (light blue isosurfaces)
\begin{eqnarray}
\tilde{w}=w-\frac{1}{2\upi}\int_0^{2\upi} w \cd\theta. \label{wtilde}
\end{eqnarray}
Note that this component does not contain the base flow contribution; if we plot $w$ instead, it is dominated by the base flow, as indicated by the red, circular contour. 
The streaks are supported by 
the near-wall wavy flow structure, which are best visualised by the azimuthal velocity (green isosurface). 
As shown by \cite{2021Poiseuille}, for the lower neutral curve, the wave structure is concentrated in a layer of $O(Re^{-1/3})$ (see figure~\ref{fig:sketch}). 
For the upper neutral curve, 
the strong wall undulation makes it more difficult for the wave to remain attached to the wall; this observation may provide a partial explanation for the stabilisation mechanism.
Waves with larger azimuthal wavenumbers might be more readily attached to the pipe wall, as they are less affected by its azimuthal curvature.

\begin{figure}
    \centering
    \includegraphics[width=0.75\linewidth]{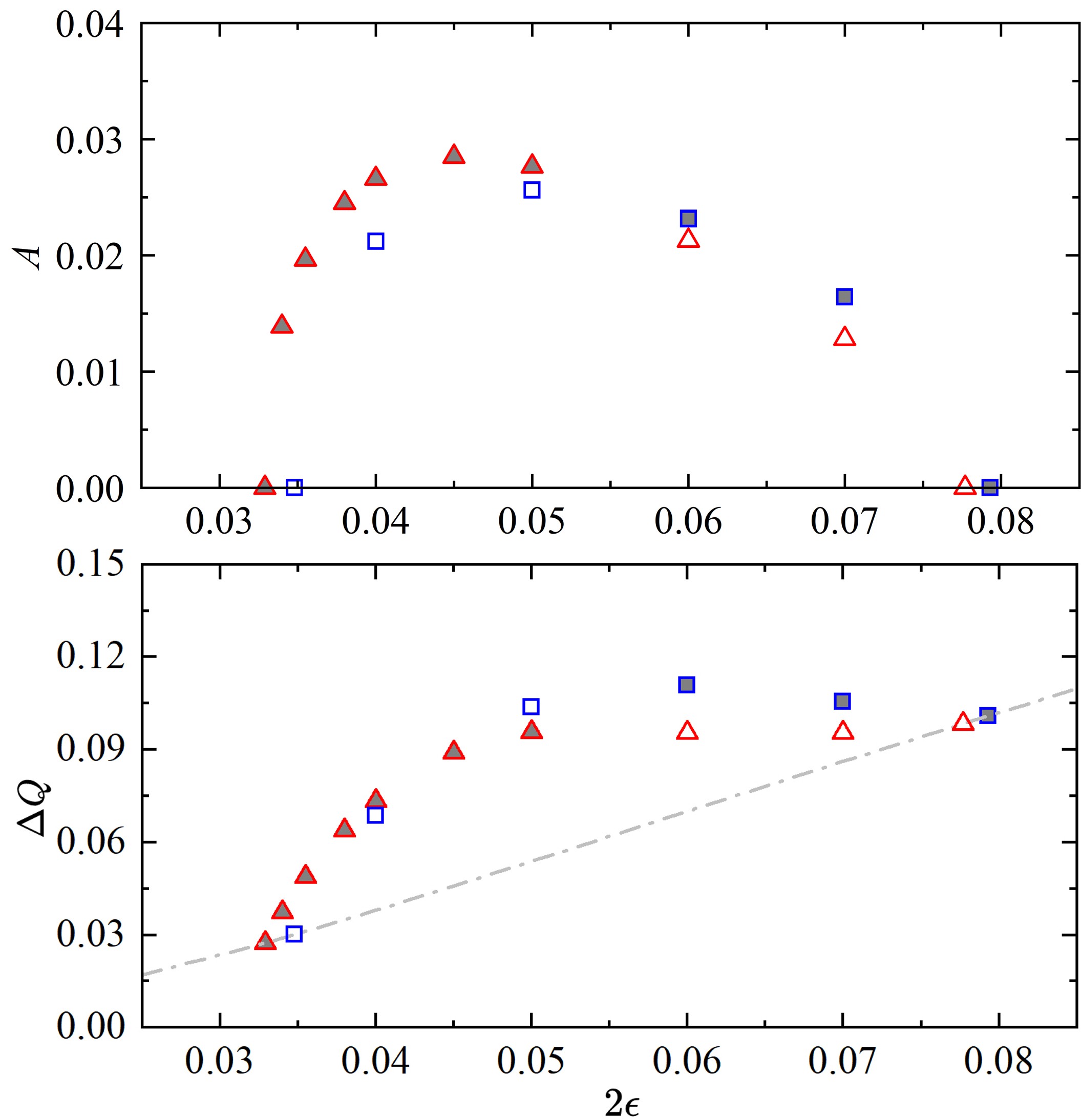}
     \put(-290,290){(\textit{a})}
      \put(-290,145){(\textit{b})}
    \caption{Bifurcation diagram of the steady ECS obtained using DNS at $Re=3000$. The red triangles and blue squares are ECS found by imposing 3- and 4-fold azimuthal symmetry, respectively. The grey shading of the symbols indicates that DNS without symmetry restrictions converged to a steady ECS with fold symmetry. (\textit{a}) Amplitude of the non-axisymmetric component. (\textit{b}) Flux deviation from the laminar Hagen-Poiseuille flow. The grey dot-dashed curve shows outcomes for axisymmetric base flows. 
    %(\textit{a}) Average energy and (\textit{b}) flux at different wall amplitude at $Re=3000$. Triangles, squares and cross indicate results obtained imposing three-fold, four-fold and no rotational symmetry, respectively. Filled and open symbols indicate stable and unstable solutions, respectively. Black dashed line denotes the axisymmetric states.
    %[also axisym][two end points need calculation.][extend black data a bit more. [0.025,0.085] say.][waiting for more points]
    %[put fig 3 panel (\textit{a}) and this panel to one figure. Share x axis. xrange 0.025-0.085][axisim flux, remove points and only show line by thin dashed][we do not need red line in flux][Use amplitude rather than energy][are you sure 0.05, 0.07 are ok?]
    %[change black dashed to grey dot dashed]
    }
    \label{fig:3e3}
\end{figure}
The green open circles in figure~\ref{fig:neutralcurve}\,(\textit{b}) indicate the {maximum-$Re$} parameters used in the DNS of \cite{boc2007,saha2015}. 
Their corrugation wavelength  $L=4\pi/15\approx 0.838$, {axial wavenumber $\alpha=7.5$,} is similar to ours. 
A green open circle is also included in figure~\ref{fig:neutralcurve}\,(\textit{a}) to point out the DNS studied by \cite{he2026Asymmetric}.
At this parameter, the regular turbulent state and the aforementioned peculiar asymmetric chaotic states coexist bistably. 
The sustenance of the former requires sufficiently long pipes. However, the latter naturally maintains unit axial periodicity, and this finding partly motivates our focus on a unit-module domain. 
In \S\,\ref{sec.dns}, we examine the parameter values indicated by the green dashed lines in figure~\ref{fig:neutralcurve}\,(\textit{a}) to study the very onset of the non-axisymmetric nonlinear coherent states. At the end of that section, we will comment further on those previous DNS studies.

%, which exhibits a strongly asymmetric mean flow. 

%\begin{eqnarray}
%A=\left. \frac{d\text{Ai}}{dx} \right|_{x=0}\approx 0.2588194.
%\end{eqnarray}
%$A=\text{Ai}'(0)\approx 0.2588194$

%[write neutral result, I do not remember]

%\begin{figure}
%	\centering
%    \subfigure{\label{fig.E3e3004}
%    \includegraphics[height=4.4cm]{JFMfig/E3e3004.jpg}}
%    \put(-150,110){(\textit{a})}
%    \hspace{5pt}
%    \subfigure{\label{fig.E3e3005}
%    \includegraphics[height=4.4cm]{JFMfig/E3e3005.jpg}}
%    \put(-150,110){(\textit{b})}
%    \\[0pt]
%    \hspace*{5pt}
%    \subfigure{\label{fig.E3e3006}
%    \includegraphics[height=4.8cm]{JFMfig/E3e3006.jpg}}
%    \put(-130,110){(\textit{c})}
%     \hspace{5pt}
%    \subfigure{\label{fig.E3e3007}
%    \includegraphics[height=4.8cm]{JFMfig/E3e3007.jpg}}
%    \put(-130,110){(\textit{d})}
%	\caption{Time evolution of $\sqrt{E_3}$ and $\sqrt{E_4}$ in case of (\textit{a}) $2\epsilon=0.04$ and (\textit{b}) $2\epsilon=0.06$. 
    %[still computing 0.045?][no why?][4 fold computation missing]
%    [Check 3 fold state at 0.06 to full to see if it is unstable. It is possible that both 3 and 4 are stable.]
%}
%    \label{fig.avgE}
%\end{figure}

\begin{figure}
    \centering
    \includegraphics[width=0.7\linewidth]{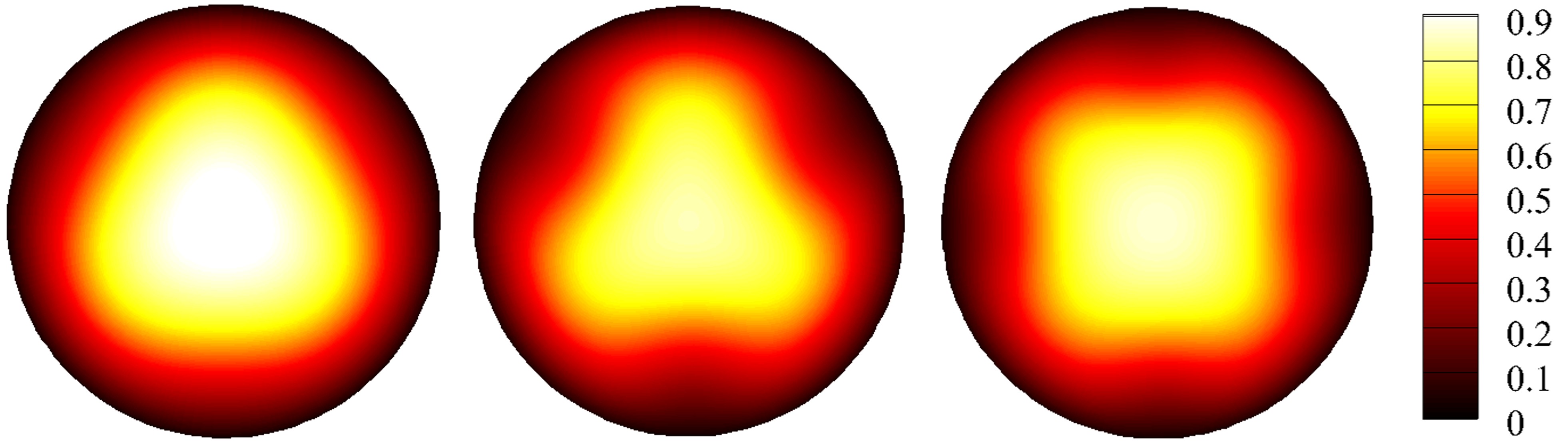}
    \put(-270,65){(\textit{a})}
    \put(-190,65){(\textit{b})}
    \put(-115,65){(\textit{c})}
    \caption{Axially averaged streamwise velocity of the steady states     
    obtained  at $Re=3000$.
    Colour maps are plotted on disks of radius $1-2\epsilon$.
    (\textit{a}) $2\epsilon=0.034$, (\textit{b}) $2\epsilon=0.05$, (\textit{c}) $2\epsilon=0.07$.}
    \label{fig:3e3W}
\end{figure}

%===============================================================================
\subsection{Direct numerical simulations}
\label{sec.dns}

%\begin{figure}
%    \centering
%    \includegraphics[width=0.7\linewidth]{JFMfig/3e3field.jpg}
%     \put(-280,80){(\textit{a})}
%    \put(-130,80){(\textit{b})}
%    \caption{Flow field visualized at $Re=3000$ using the 80\% maximum of $w$ (red isosurface) and 60\% maximum of $|u|$ (green isosurface). The colormap shows the $w$ at $z=0$. (\textit{a}) $2\epsilon=0.04$,  (\textit{b}) $2\epsilon=0.07$.}
%    \label{fig:placeholder}
%\end{figure}

Figure~\ref{fig:3e3} summarises the DNS results at $Re=3000$. Each simulation is initialised {from the base state with the addition of} a small random perturbation of amplitude $O(10^{-4})$. All runs converge to steady states exhibiting either 3- or 4-fold azimuthal symmetry: {red- and blue-bordered triangles/squares, respectively; grey-filled symbols represent these unconstrained outcomes}. We also performed DNS with the fold symmetry imposed; the results {that converge distinctly from the full DNS} are indicated by {open} red triangles (3-fold) and blue squares (4-fold). 
Panel (\textit{a}) can therefore be interpreted as a bifurcation diagram showing the steady 3-fold and 4-fold symmetric ECS branches bifurcating from the lower and upper neutral curves, respectively. Panel (\textit{b}) shows the corresponding $\Delta Q$. The grey dot-dashed line shows that the flux of the axisymmetric base flow drops relative to the smooth wall case.
The reduction in flow rate, \citep[see also][]{boc2007,saha2015} is more pronounced when {three-dimensional} streak structures emerge.
The results of figure~\ref{fig:3e3W} suggest that this reduction is caused by near wall low-speed streaks (indicated there in dark colours).

\begin{figure}
	\centering
    \subfigure{\label{fig.E3e3SE}
    \includegraphics[height=4.5cm]{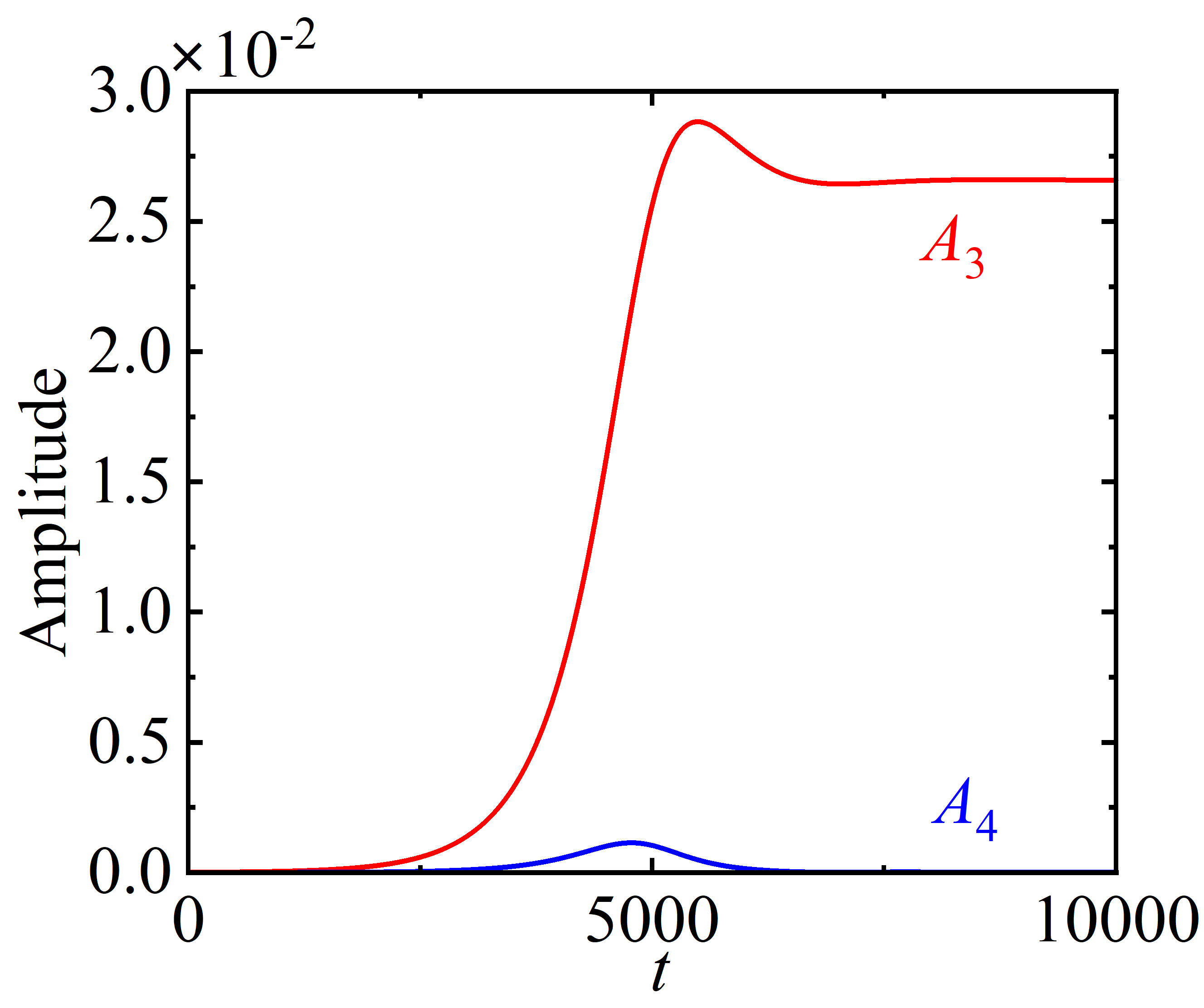}}
    \put(-155,110){(\textit{a})}
%        \hspace{5pt}
    \subfigure{\label{fig.E3e3OE}
    \includegraphics[height=4.5cm]{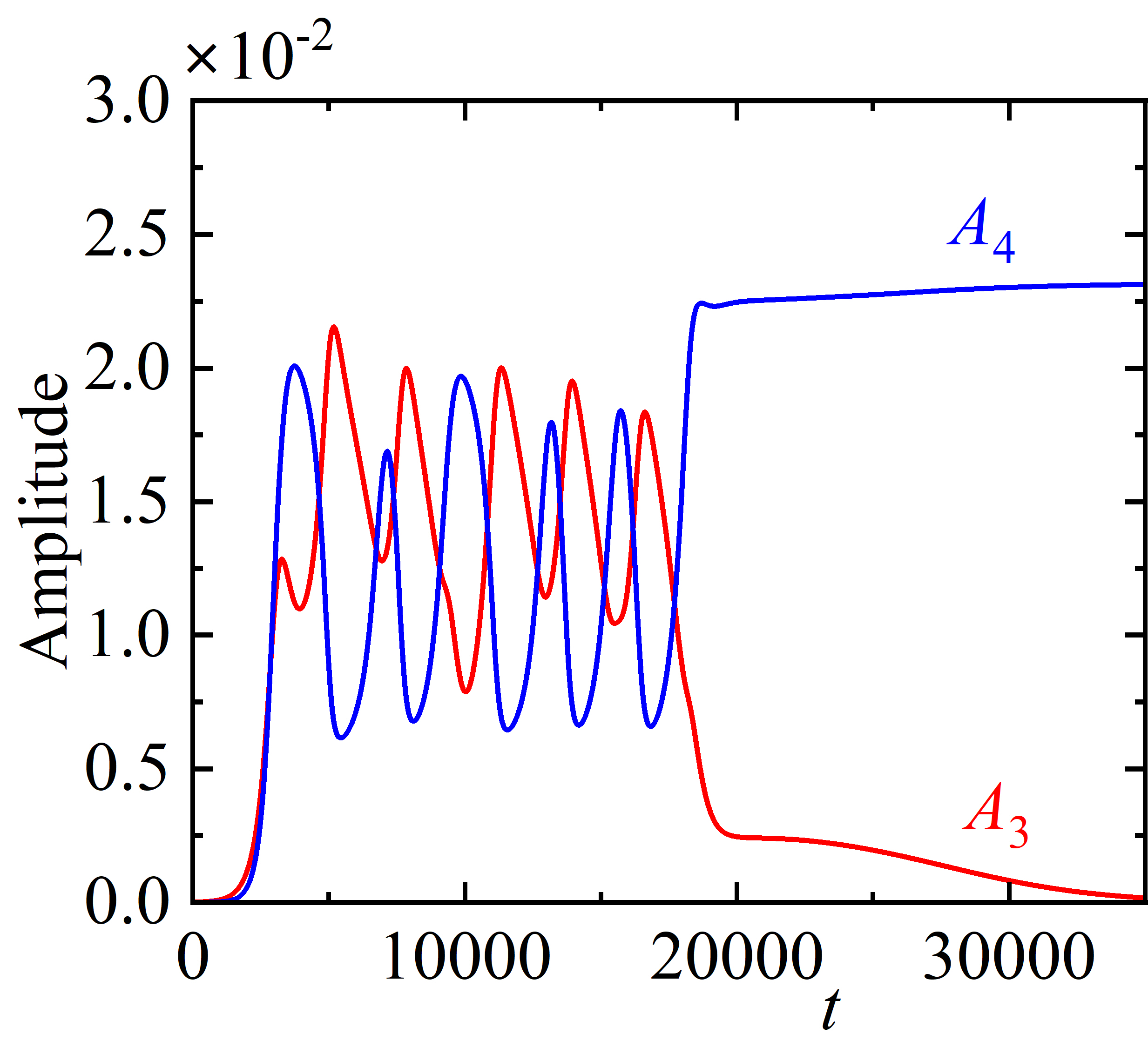}}
    \put(-145,110){(\textit{b})}
	\caption{Time evolution of the amplitudes $A_m=E_m^{1/2}$, $m=3,4$, at $Re=3000$. (\textit{a}) $2\epsilon=0.04$, (\textit{b}) $2\epsilon=0.06$. %[origin of t]%[Ak to Amplitude, colour the labels] %[3 for red, 4 for blue]
}
    \label{fig.avgE3e3}
\end{figure}

Figure~\ref{fig:3e3} also suggests that the {fold-symmetric} ECS are stable immediately after bifurcation, but lose stability as their amplitude increases. 
%While this is broadly true, the transition within the intermediate unstable region is complicated.
Figure~\ref{fig.avgE3e3}\,(\textit{a}) shows time series obtained at $2\epsilon=0.04$. In this case, the flow field smoothly approaches the 3-fold symmetric ECS. 
However, as shown in figure~\ref{fig.avgE3e3}\,(\textit{b}), a slightly larger wall undulation amplitude ($2\epsilon=0.06$) induces oscillations before the flow finally approaches a steady state. In general, the transition within the middle of the unstable region is not simple, {though the eventual outcomes are steady}.

\begin{figure}
    \centering
    \includegraphics[width=0.75\linewidth]{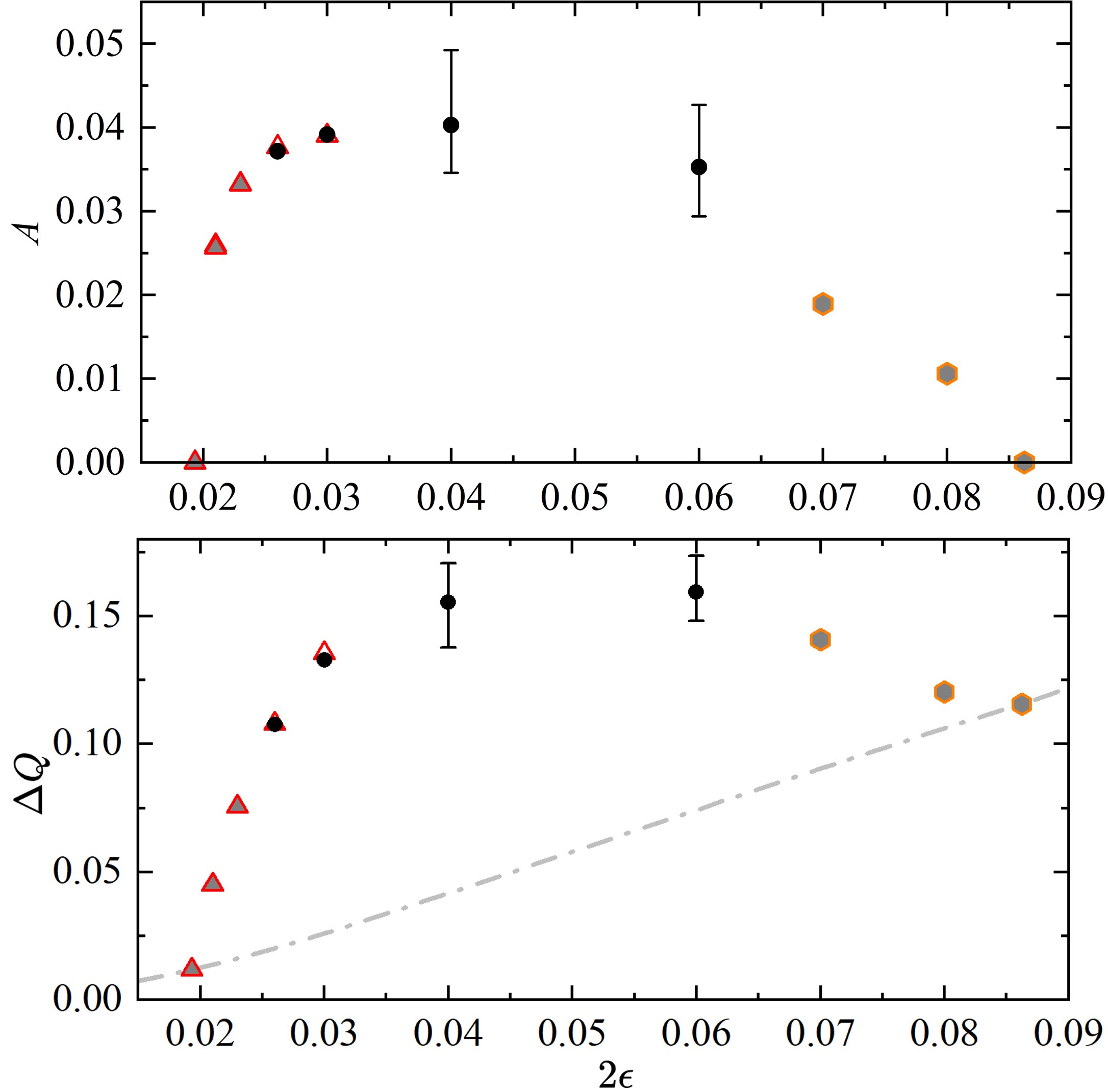}
     \put(-290,280){(\textit{a})}
      \put(-290,140){(\textit{b})}
    \caption{
    A plot similar to figure~\ref{fig:3e3}, but for $Re=5000$. An orange hexagon with grey shading %\hugh{(Xuerao, I think the hexagons need to be a little larger.)} 
    indicates that the steady state can be obtained from DNS both with and without imposing 6-fold symmetry. A black circle without an error bar indicates convergence to a steady ECS with no fold symmetry. The presence of error bars indicates fluctuations in the signal, while the black circle represents its time average. %\textcolor{red}{[you forgot updating left two black points]}
   % [b needs update]
   }
    \label{fig:5e3}
\end{figure}

\begin{figure}
	\centering
    \subfigure{\label{fig.E5e3SE}
    \includegraphics[height=4.5cm]{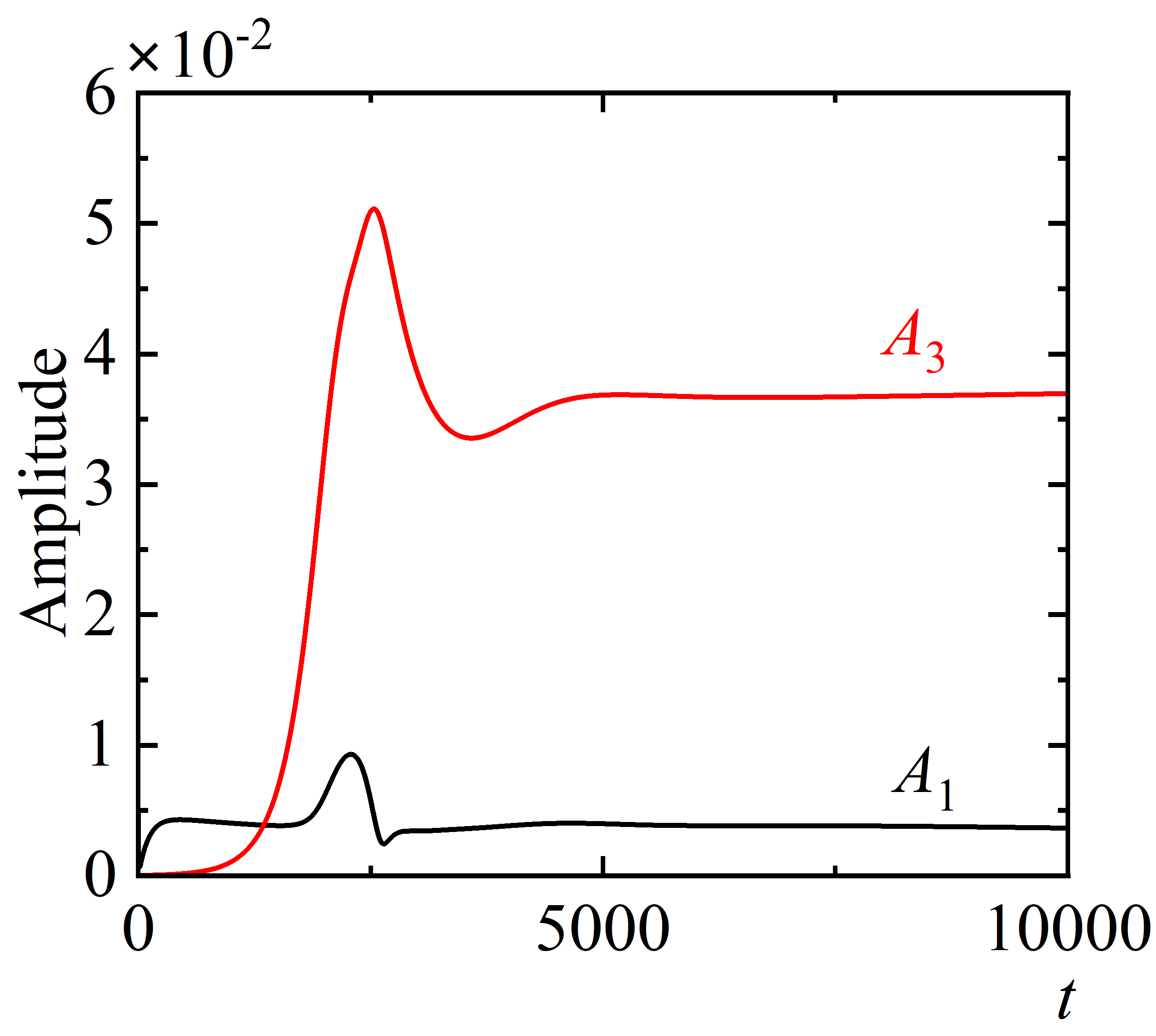}}
    \put(-145,110){(\textit{a})}
%        \hspace{5pt}
    \subfigure{\label{fig.E5e3OE}
    \includegraphics[height=4.5cm]{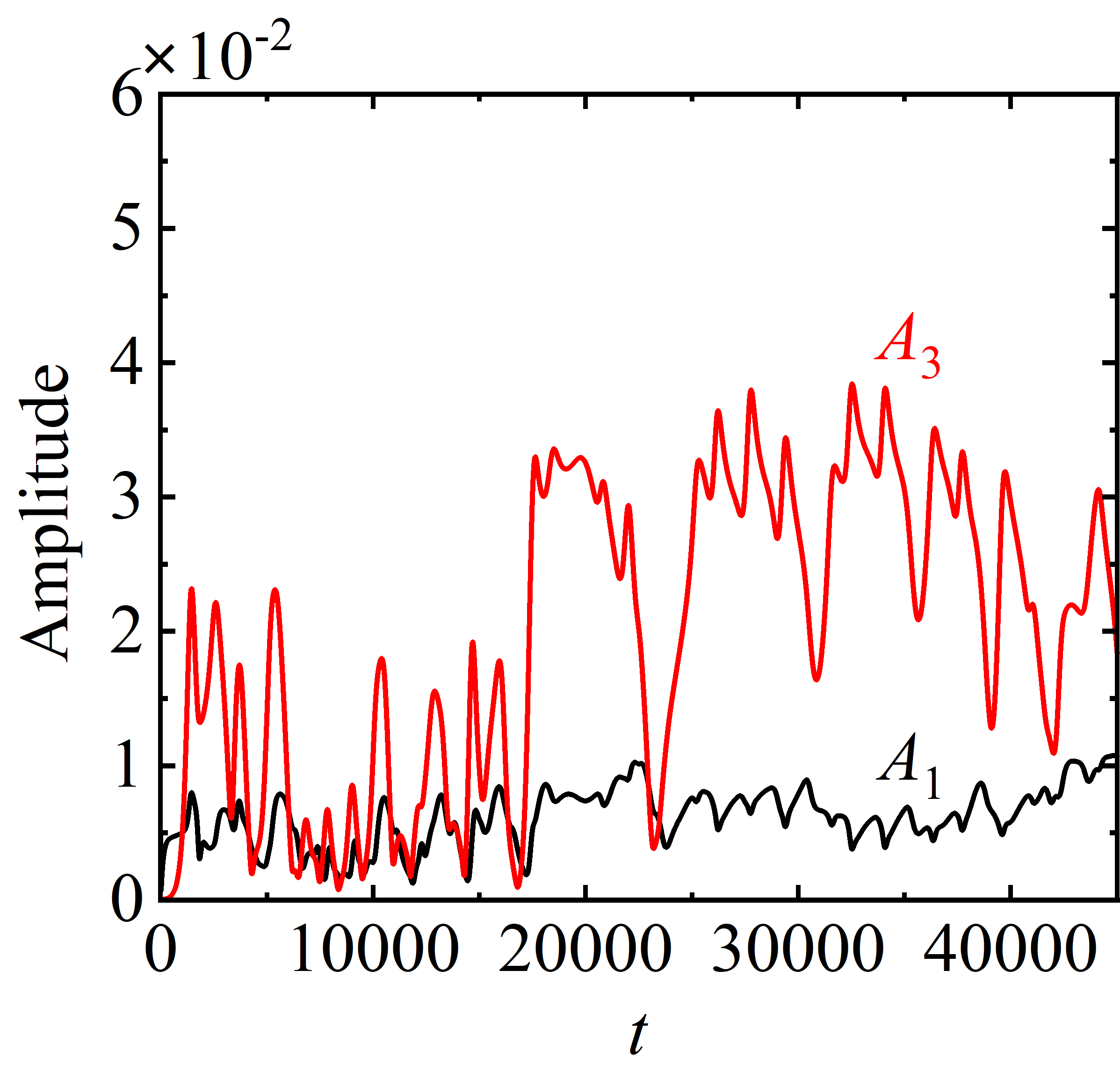}}
    \put(-135,110){(\textit{b})}
	\caption{Time evolution of the amplitudes $A_m=E_m^{1/2}$, $m=1,3$, at $Re=5000$. (\textit{a}) $2\epsilon=0.03$, (\textit{b}) $2\epsilon=0.04$. %[combine with fig 6 to save space?]
    %[under checking and updating][use 3s only when solution has 3 fold symmetry][so 0.03 is not 3s][0.03 is 3s][has mode 1][why panel b has non zero e1 Then you have 2 different solutions what is shown in b  is clearly not 3s][I calculated 0.03 both by 3 fold symmetry and full circle, b is from full circle simulation][3s means mode 3 dominates and stable][no][so in a, we need to put total energy][still evolving 0.04 and 0.06, will add points between 0.02-0.03][$2\epsilon=0.05$ is wired, 0.04 and 0.06 are all unsteady, but 0.05 is steady. also need to check 0.03][checked the streamwise vorticity is antisymmetric, so wave is mirror symmetric.]
}
    \label{fig.avgE5e3}
\end{figure}

\begin{figure}
    \centering
    \includegraphics[width=0.7\linewidth]{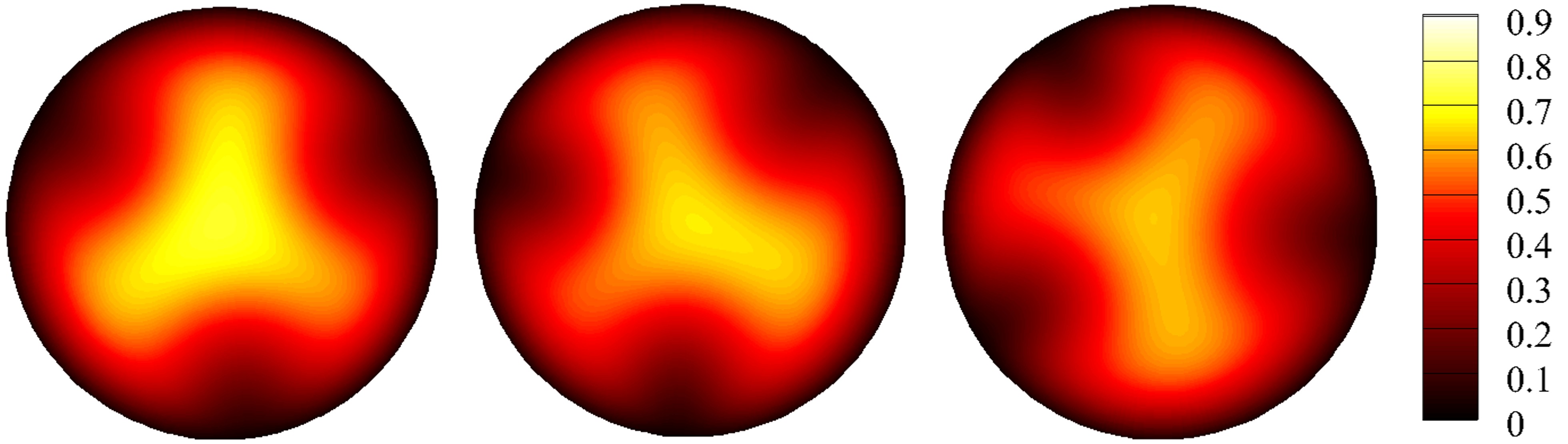}
    \put(-270,65){(\textit{a})}
    \put(-190,65){(\textit{b})}
    \put(-115,65){(\textit{c})}
    \caption{Axially averaged streamwise velocity 
    obtained  at $Re=5000$. Panel (\textit{a}) is the steady state obtained in figure~\ref{fig.avgE5e3}\,(\textit{a}). The format is the same as figure \ref{fig:3e3W}. 
    Panels (\textit{b}) and (\textit{c}) show snapshots of the DNS obtained in figure~\ref{fig.avgE5e3}\,(\textit{b}) at $t=25\,000$ and $t=45\,000$, respectively.}
    \label{fig:5e3W}
\end{figure}

We also performed similar DNS computations
at $Re=5000$. Figure~\ref{fig:5e3} shows the bifurcation diagram, in which the three leftmost (rightmost) points  converge to 3-fold (6-fold) symmetric steady states. For cases in which azimuthal fold symmetry was not observed in the final state, we have used a black circle to indicate time-average values, with error bars representing the fluctuations. 
Of these four points, the two on the left converge to steady states and therefore have no error bars. The time series at $2\epsilon=0.03$ is shown in figure~\ref{fig.avgE5e3}\,(\textit{a}). A non-zero value of $A_1$ seen in the final state suggests the emergence of a new steady solution branch from the 3-fold ECS through an azimuthal subharmonic bifurcation. 
The streamwise velocity field for this state is depicted in figure~\ref{fig:5e3W}\,(\textit{a}). 
Interestingly, similar flow fields are observed in snapshots of the chaotic state sustained at $2\epsilon=0.04$ (figure~\ref{fig.avgE5e3}\,\textit{b}); see  figures~\ref{fig:5e3W}\,(\textit{b}) and (\textit{c}). 
%what is initial condition? Small random?

To close this section,  we briefly comment on {results from DNS performed using multiple axial} modules.
\begin{itemize}
\item We performed several DNS in the linearly stable regimes shown in figure~\ref{fig:neutralcurve}\,(\textit{b}), imposing an axial periodicity of 12 times the wall corrugation wavelength (\ie 12 axial modules used), but detected no instabilities. Floquet analysis would allow us to investigate the stability to more general perturbations, but that is beyond the scope of the present work.

\item The stable steady ECS identified in the unit-module DNS seem to remain stable in multi-module DNS. 
For example, the 6-fold ECS
found at $2\epsilon=0.07$ in figure~\ref{fig:5e3}
%[{\color{red}{should be figure \ref{fig:5e3}?[ok. there is no 0.07 in 6b]}}]
persists in a 12-module domain. 
\cite{he2026Asymmetric} employed the same flow configuration, but at a slightly higher Reynolds number of $Re=7000$. 
At this $Re$, the 6-fold ECS becomes unstable to azimuthally submarmonic perturbations, leading to the emergence of the anomalous asymmetric chaotic state. Nevertheless, as mentioned earlier, the unit axial periodicity is still well preserved throughout the flow evolution.

\item \cite{he2026Asymmetric} also found that an asymmetric steady ECS underpins the asymmetric chaotic state. 
The origin of the ECS is speculated to be a subharmonic bifurcation from a fold-symmetric ECS. Our results at $Re=5000$ indeed show such a bifurcation.

\item The regular turbulence observed by \cite{he2026Asymmetric} is qualitatively similar to that seen in \cite{boc2007,saha2015} at $Re_{\tau}=314$ ($Re=49\,298$ in our definition). The axial periodicity used in the latter study ($z\in [0,4\upi]$, 15 modules {each of axial {corrugation} wavenumber $\alpha=7.5$}) is comparable to that used in the former pair ($z\in [0,12]$, {
%axial wavenumber 
$\alpha=2\upi$}).

%As reported in that paper, a computational domain comprising 12 modules with $L=1$ sustains a turbulent state even at $Re=7000$.
%, but they imposed periodicity over $z\in [0,4\pi]$ to cover 15 modules. 
%The DNS are performed at $Re=314^2/2\approx 50\,000$ to sustain fully turbulent states. 

\end{itemize}

%Floquet analysis would allow us to investigate the stability to more general perturbations, but this is beyond the scope of the present paper.

%seems to be a precursor to the phenomenon reported by He et al (2026b).
%, in which an asymmetric ECS underpins the asymmetric chaotic state at slightly higher $Re$. 
%Curiously, the asymmetric chaotic state retains unit axial periodicity. 
%Another chaotic attractor, corresponding to regular turbulence, also exists at the same parameters, but it does not exhibit such short axial periodicity.
%In addition, another chaotic attractor emerges, depending on the initial condition. This anomalous chaotic state has an asymmetric mean flow, with the $m=1$ and $m=2$ modes dominating. 

%A small perturbation first triggers a transition to an ECS with a fold azimuthal symmetry, followed by 

%We also remark that at 7000 transient symmetry maintains periodicity ..

%------------------------------
%Figure 4, $Re=3000$ bifurcation diagram. 

%grey points .. full pipe

%fold symmetry is imposed ..

%Figure 5 .. heat map in a disk. Several values of $2\epsilon$ (e.g. 0.035, 0.05, 0.07).

%Figure 6, $Re=3000$, time series $0.04,0.06$, red A3, blue A4

%Figure 7, $Re=5000$ bifurcation diagram.

%Figure 8, $Re=5000$, time series. 0.03 and 0.04

%%%%%%%%%%%%%%%%%%%%%%%%%%%%%%%%%%%%%%%%%%%%%%%%%%%%%%%%%%%%%%%%%%%%%%%%%%%%%%%%%%%
\section{Derivation of the reduced problems}
\label{sec.deriv}

Here, we assume large $Re$ and small $\epsilon$, and seek ways to obtain an approximate solution.
In \S\,\ref{sec.apr} we derive the APR system, clarifying the assumptions used. Then in \S\,\ref{sec.asym} matched asymptotic expansion analysis is applied to the APR system to find a further reduced system. The key point here is that the latter system can also be derived through a systematic asymptotic analysis of the full governing equations.
This implies that the APR system retains all leading-order terms in the asymptotic analysis, thereby justifying the assumptions underlying the APR. 
The full asymptotic analysis is straightforward but involves laborious algebra, so we omit the details here.

The matched asymptotic expansion splits the flow field into three regions: the bulk, the near wall critical layer of thickness $O(Re^{-1/3})$, and the wavy wall layer of thickness $O(\epsilon)$ (see figure~\ref{fig:sketch}). 
The analysis of the wavy wall layer is given in \S\,\ref{sec.bcs}. 
As in the linear case studied by \cite{2021Poiseuille}, the combined parameter defined in (\ref{RRR}) is assumed to be $O(1)$.
This assumption ensures that $\epsilon\ll Re^{-1/3}$, so the wavy wall layer is much thinner than the near wall critical layer. 
Note that the APR does not distinguish between the bulk region and the near wall critical layer.
This is because the APR retains viscous effects on the waves, which are higher-order effects in the bulk region. 

%The latter wave becomes singular at the critical layer within the bulk flow when the system is  fully reduced.  However, in the APR the viscosity  regularise the singularity.

%APR again marges this critical layer to the bulk region.
%The analysis in the following sections is somewhat technical, so readers who are not interested in the details may skip ahead to section 5.

%==========================================================================
\subsection{Asymptotic preserving reduction}
\label{sec.apr}

In the APR approach we write the flow field as
\begin{subequations}\label{APRexp}
\begin{alignat}{2}
u&=Re^{-1}&u_0(r,\theta)&+\epsilon (u_1(r,\theta)E+\text{c.c.}),\\
v&=Re^{-1}&v_0(r,\theta)&+\epsilon (v_1(r,\theta)E+\text{c.c.}),\\
w&=       &w_0(r,\theta)&+\epsilon (w_1(r,\theta)E+\text{c.c.}),\\
p&=Re^{-2}&p_0(r,\theta)&+\epsilon (p_1(r,\theta)E+\text{c.c.}).
\end{alignat}
\end{subequations}
%\textcolor{red}{constant pressure gradient part is not needed} \hugh{If we clean up the treatment following (2.2), we could drop the constant gradient part above without comment.}
The subscripts 0 and 1 denote the vortex and wave components, respectively.
The shorthand notation $E=\ce^{\ci\alpha z}$ is introduced, where $\alpha=2\upi/L$ is the axial wavenumber. 
Among the streamwise-independent velocity components, $w_0$ represents streaks, while $u_0,v_0$ form rolls.

The APR system can be derived under the following three assumptions. 
First, we assume that the wave component satisfies the 
\NavSto\ equations linearised about the streak: 
\begin{subequations}\label{waveeq}
\begin{eqnarray}
\ci\alpha w_0u_1+\partial_rp_1=Re^{-1}(\triangle_{\alpha} u_1-r^{-2}u_1-2r^{-2}\partial_{\theta}v_1),\\
\ci\alpha w_0v_1+r^{-1}\partial_{\theta}p_1=Re^{-1}(\triangle_{\alpha} v_1-r^{-2}v_1+2r^{-2}\partial_{\theta}u_1),\\
\ci\alpha w_0w_1+u_1\partial_rw_0+v_1r^{-1}\partial_{\theta}w_0+\ci\alpha p_1=Re^{-1}\triangle_{\alpha} w_1,\\
\partial_r u_1+r^{-1}u_1+r^{-1}\partial_{\theta}v_1+\ci\alpha w_1=0.
\end{eqnarray}
\end{subequations}
%[move viscous terms to the right hand side, put other terms on the left hand side]
Here we defined the operator $\triangle_{\alpha} =\mathcal{L}-\alpha^2$, where 
$\mathcal{L}=\partial_r^2+r^{-1}\partial_r+r^{-2}\partial_{\theta}^2$, 
%\frac{1}{r}\frac{\partial}{\partial r}(r\frac{\partial f}{\partial r})+\frac{1}{r^2}\frac{\partial^2 }{\partial \theta^2}.
to simplify the notation. 
The second assumption is that, in the $z$-averaged \NavSto\ equations, the Reynolds stress term in the streamwise momentum equation is negligible. The roll--streak part of the governing equation is therefore obtained as
\begin{subequations}\label{vortexeq}
\begin{eqnarray}
\mathcal{D}u_0-\frac{v_0^2}{r}+\frac{\partial p_0}{\partial r}-\mathcal{L}u_0
+\frac{u_0}{r^2}+\frac{2}{r^2}\frac{\partial v_0}{\partial \theta}=-Re^2\epsilon^2f_u,\\
\mathcal{D}v_0+\frac{u_0v_0}{r}+r^{-1}\frac{\partial p_0}{\partial \theta}-\mathcal{L}v_0+\frac{v_0}{r^2}-\frac{2}{r^2}\frac{\partial u_0}{\partial \theta}=-Re^2\epsilon^2f_v,\label{VVV}\\
\mathcal{D}w_0-4-\mathcal{L}w_0=0,\\
\frac{\partial u_0}{\partial r}+\frac{u_0}{r}+\frac{1}{r}\frac{\partial v_0}{\partial \theta}=0,
\end{eqnarray}
\end{subequations}
where $\mathcal{D}=u_0\partial_r+v_0r^{-1}\partial_{\theta}$. %[move all the terms except for Reynolds stress to the left hand side]
The Reynolds stresses in the radial and azimuthal momentum equations are  found as
\begin{subequations}\label{fuv}
\begin{eqnarray}
f_u=r^{-1}\{\partial_r(ru_1u^{\dagger}_1)+\partial_{\theta}(u_1v^{\dagger}_1)-v_1v^{\dagger}_1\}+\text{c.c.},\\
f_v=r^{-1}\{\partial_r(ru_1v^{\dagger}_1)+\partial_{\theta}(v_1v^{\dagger}_1)+u_1v^{\dagger}_1\}+\text{c.c.},
\end{eqnarray}
\end{subequations}
where $\dagger$ represents complex conjugation. 
The final assumption is that the effect of the wavy wall can be accounted by imposing the following boundary conditions at $r=1$:
\begin{subequations}\label{BCBCBC}
\begin{eqnarray}
u_0=v_0=w_0=u_1=v_1=0,\\
\partial_r{u}_{1}=\ci\alpha \partial_r{w}_{0}.\label{BCBC}
\end{eqnarray}
\end{subequations}
The non-trivial part of the boundary condition, (\ref{BCBC}), is derived in the next section.

%[Xuerao check above][checked]

%Numerical method.

The APR problem can be solved by modifying the travelling wave solver in cylindrical coordinates developed in \cite{deguchi2011} and \cite{deguchi2013}. 
The code first applies the poloidal-toroidal decomposition
\begin{subequations}\label{potdecomp}
\begin{eqnarray}
u=-r^{-2}\partial_{\theta}^2\phi-\partial_z^2\phi,\\
v=\partial_{r\theta}(r^{-1}\phi)+\partial_z\psi,\\
w=\overline{w}+r^{-1}\partial_{rz}(r\phi)-r^{-1}\partial_\theta\psi,
\end{eqnarray}
\end{subequations}
%[need to convert subscript to derivative]
after which the poloidal potential $\phi(r,\theta,z,t)$, toroidal potential $\psi(r,\theta,z,t)$, and mean flow $\overline{w}(r)$ are expanded as
\begin{subequations}\label{specexp}
\begin{eqnarray}
\phi=\sum_{l=0}^K \sum_{\substack{m=-M  \\ (m,n) \neq (0,0)}}^M \sum_{n=-N}^N X_{1lmn}\Phi_l^{(m)}(r)\ce^{\ci m\theta+\ci n\alpha (z-ct)},\\
\psi=\sum_{l=0}^K \sum_{\substack{m=-M  \\ (m,n) \neq (0,0)}}^M \sum_{n=-N}^N X_{2lmn}\Psi_l^{(m)}(r)\ce^{\ci m\theta+\ci n\alpha (z-ct)},\\
\overline{w}=(1-r^2)+\sum_{l=0}^K X_{1l00}\Psi_l^{(0)}(r).
\end{eqnarray}
\end{subequations}
\cite{deguchi2013} employed
the radial basis functions 
\begin{subequations}\label{basisphipsi}
\begin{align}
\Phi_l^{(m)}(r)&=\begin{cases}
r(1-r^2)^2T_{2l}(r)    &\text{if $m=0$},\\
r(1-r^2)^2T_{2l+1}(r) &\text{if $m$ is odd},\\
r^3(1-r^2)^2T_{2l}(r) &\text{if $m$ is even and $m\neq 0$},
\end{cases}
\\
\Psi_l^{(m)}(r)&=\begin{cases}
r(1-r^2)T_{2l}(r)   &\text{if $m$ is even},\\
r(1-r^2)T_{2l+1}(r) &\text{if $m$ is odd},
\end{cases}
\end{align}
\end{subequations}
%\textcolor{magenta}{[comment on 4 July: typo, Psi basis is wrong]}
where $T_l(r)$ is the $l$th Chebyshev polynomial, 
%Evaluating the governing equations at the collocation points $r_k=\cos((k+1)\pi/(2N+4)), k=0,1,\dots,N$
%$\Phi_l^{(m)}=$ and $\Psi_l^{(m)}=$ used 
to guarantee the regularity condition at the pipe centreline and $\Psi_l^{(m)}=\Phi_l^{(m)}=\partial_r\Phi^{(m)}_l=0$ at $r=1$. 
Substituting the above expansions into the \NavSto\ equations and applying Fourier--Galerkin and Chebychev-collocation discretisations gives a set of algebraic equations for the spectral coefficient $X_{jlmn}$ and the phase speed $c$, which can be solved using \NR\ iterations. Reconstructing the flow field from the converged solution provides a good approximation to the travelling waves in smooth wall pipe flow when the spectral expansions are truncated at sufficiently large $K$, $M$, and $N$. 

In \cite{song2025three}, the \NavSto\ code was modified to solve the APR equations (\ref{waveeq}--\ref{fuv}). %(\ref{vortexeq}). 
Therefore, our remaining task is to implement the wavy wall boundary conditions (\ref{BCBCBC}). 
To this end, we replace $\phi$ and $\psi$ in (\ref{potdecomp}) by $\phi+\check{\phi}$ and $\psi+\check{\psi}$, respectively, 
and write the additional terms as
\begin{eqnarray*}
\check{\phi}= \sum_{m=-M}^M\check{X}_{1m}\check{\Phi}^{(m)}(r) \ce^{\ci m\theta+\ci\alpha z},~~~\check{\psi}= \sum_{m=-M}^M\check{X}_{2m}\check{\Psi}^{(m)}(r) \ce^{\ci m\theta+\ci\alpha z}.
\end{eqnarray*}
%\textcolor{red}{[I think modifying phi is not enough. If we modify $\phi$ to $\phi+\check{\phi}$, then BC for $v_1$ is not satisfied. $\psi$ needs extra term. Do you agree? ][or we need $(r^{-1}\check{\phi})_r=0, \check{\phi}\neq 0$]}[right v1's bc not satisfied]
%[we need summation, to be modified]
using  %$\check{\Phi}(r)=r(r-1)$.
\begin{subequations}
\begin{align}
\check{\Phi}^{(m)}(r)&=\begin{cases}
r(r-1)&   \text{if $m=0$},\\
r^2(r-1)& \text{if $m$ is odd},\\
r^3(r-1)& \text{if $m$ is even and $m\neq 0$}.
\end{cases}\\
\check{\Psi}^{(m)}(r)&=\begin{cases}
r&     \text{if $m$ is even},\\
r^2&   \text{if $m$ is odd}.
\end{cases}
\end{align}
\end{subequations}
%Note that $\check{\Phi}^{(m)}=0$ and $\partial_r\check{\Phi}^{(m)}=1$ at $r=1$. 
Substituting the new form of the velocity into the boundary condition (\ref{BCBC}) and applying Galerkin projection yields 
\begin{equation}
\check{X}_{1m}=\begin{cases}
-2\ci\alpha^{-1}(1+\sum_{l=0}^KX_{1l00})& \text{if $m=0$},\\
-2\alpha m(m^2+\alpha^2)^{-1}\sum_{l=0}^KX_{2lm0}& \text{otherwise}.
\end{cases}
\end{equation}
Furthermore, to satisfy the boundary condition for $v_1$, we need to set
\begin{eqnarray}
\check{X}_{2m}=-\alpha^{-1}m\check{X}_{1m}.
\end{eqnarray}
%\begin{eqnarray*}
%0=2i\alpha(1+\sum_lX_{1l00})+\alpha^2\check{X}_0,\\
%0=(m^2+\alpha^2)\check{X}_m+2\alpha m\sum_lX_{2lm0}, m=1,..,M
%\end{eqnarray*}
%[something like that?][For the first eq, I didn't get the last term $2\alpha\sum_lX_{2l00}$][ok]
Note that the waves induced by the wavy wall are stationary, so we set $c=0$ in (\ref{specexp}). The spectral coefficients obtained through \NR\ iterations are used to reconstruct the flow field.
For all APR solutions presented in this work, the choices  $K=100$ and $M=50$ are sufficient to fully resolve the spatial structures.

%The coefficients $X_{jlmn}$ can be found using the Newton-Raphson method. 

%\textcolor{red}{[Need to comment on resolution somewhere]}[For nonlinear hybrid ($N=1$), at $Re=5000$, largest $K=100, M=12$ (K is over resolved); at $Re=50\,000$, $K=50$ and $M=20$ for $m=3$, $M=36$ for $m=4$ and $M=30$ for $m=6$; at $Re=10^5$, $K=100, M=20$. For travelling wave solution, at $Re=5000$, $K=30,M=47$; at $Re=50\,000$ (needs a large range, under calculation); at $Re=10^5$, $K=75,M=30$.]

%\begin{eqnarray*}
%0=
%2i\alpha
%+\alpha^2\check{X}
%+2i\alpha(\sum_l X_{1l00})
%\end{eqnarray*}
%[Xuerao check above]

%[checked]

%[New code uploaded yesterday, check neutral point, find solution using bdiagramp, check flow field][also try energy computation .. note the velocity scale][having some difficulty?][neutral point is ok. found the solution. will check flow field.]

%==========================================================================
\subsection{Derivation of the wavy wall boundary condition}
\label{sec.bcs}

In the near wall region of thickness $\epsilon$, we switch to the wall fitted coordinates defined by
\begin{eqnarray}
\mathcal{Y}=\epsilon^{-1}(1-r)+(E+\text{c.c.}),\qquad \Theta=\theta, \qquad Z=z.
\end{eqnarray}
We expand the flow field as
\begin{subequations}
\begin{eqnarray}
u=\epsilon^2 \mathcal{Y} \mathcal{U}(\Theta)E+\text{c.c.}+\cdots,\\
v=\epsilon^2 \mathcal{Y} \mathcal{V}(\Theta)E+\text{c.c.}+\cdots,\\
w=\{\epsilon\mathcal{Y}\gamma(\Theta)+\cdots\}E^0+\epsilon^2\mathcal{Y}\mathcal{W}(\Theta)E+\text{c.c.}+\cdots.
\end{eqnarray}
\end{subequations}
%\xuerao{[a small question: do we need to include $\frac{1}{2}(\epsilon^2\mathcal{Y}^2)\partial_r^2w_0|_{r=1}$ in 4.13c?[how about this][ok I changed corresponding 4.14c ok?][ok]]}
The velocity components must vanish on the no-slip wall, so the first few terms of the above expansions are essentially Taylor expansions about $\mathcal{Y}=0$. 

On exiting the wavy wall layer, we revert to the original coordinates to obtain
\begin{subequations}\label{wavyexp}
\begin{eqnarray}
u=\epsilon (1-r)\mathcal{U} E+\text{c.c.}+\cdots,\\
v=\epsilon (1-r)\mathcal{V}E+\text{c.c.}+\cdots,\\
w= \{(1-r)\gamma+\cdots\}E^0+\epsilon \{(1-r)\mathcal{W}+\gamma \}E+\text{c.c.}+\cdots.
\end{eqnarray}
\end{subequations}
These expansions should match the Taylor expansion of the bulk flow field about $r=1$, yielding
\begin{subequations}
\begin{eqnarray}
\mathcal{U}=-(\partial_ru_1)|_{r=1},~~ \mathcal{V}=-(\partial_rv_1)|_{r=1},~~\\ 
\mathcal{W}=-(\partial_rw_1)|_{r=1},~~ \gamma=-(\partial_rw_0)|_{r=1}.
\end{eqnarray}
\end{subequations}
Substituting (\ref{wavyexp}) into the continuity equation and evaluating it at $r=1$, we obtain $\mathcal{U}=i\alpha \gamma$, from which (\ref{BCBC}) follows.

%[Xuerao check above][checked]
%[$\gamma=-(\partial_rw_0)|_{r=1}=w_1|_{r=1}?$][???]

%$w=w_0+\epsilon w_1E=(r-1)w_{0r}|_{r=1}+\epsilon E(w_1|_{r=1}+(r-1)w_{1r}|_{r=1})$. Compared to 4.12c, we have $\gamma=-(\partial_rw_0)|_{r=1}=w_1|_{r=1}$?
%[I do not understand][if this is question of w1 is not vanishing at r=1 then yes but we do not have to write][ok]
%noting $\partial_r=-\epsilon^{-1}\partial_{\mathcal{Y}}, \partial_{\theta}=\partial_{\Theta}$ and $ \partial_z=(i\alpha E+\text{c.c.})\partial_{\mathcal{Y}}+\partial_Z$, we find to leading order

%===========================================================================
\subsection{Asymptotic analysis}
\label{sec.asym}

%Here, we make the same assumption for the nonlinear theory. 

%Our asymptotic analysis here assume that $\mathscr{R}$ defined in () is $O(1)$, as in the linear stability analysis by Hall \& Ozcakir (2021). 
In the bulk region, we expand the roll, streak, and wave components in (\ref{APRexp}) as
\begin{subequations}
\begin{align}
[u_0,v_0,w_0,p_0]=&[U_0,V_0,W_0,P_0](r,\theta)+\cdots,\\
[u_1,v_1,w_1,p_1]=&Re^{-1/3}[U_1,V_1,W_1,P_1](r,\theta)+\cdots.
\end{align}
\end{subequations}
Substituting those expansions into (\ref{waveeq}) and (\ref{vortexeq}) shows that all terms on the left-hand side are leading order, while those on the right-hand side are negligible. 
The inviscid wave equations can be combined into the single pressure equation
\begin{eqnarray}
\partial_r(\frac{r\partial_rP_1}{W_0^2})+ \partial_{\theta}(\frac{\partial_{\theta}P_1}{rW_0^2})-\alpha^2\frac{rP_1}{W_0^2}
%[\frac{r\alpha^2P_1}{W_0^2}]
=0.
\end{eqnarray}
Clearly, this equation becomes singular when $W_0=0$, signaling the need for a critical layer analysis around $r=1$. Indeed, viscosity is not negligible within a layer of thickness $O(Re^{-1/3})$, and hence regularises the apparent singularity. 
At first sight, the leading order bulk roll-streak equations 
\begin{subequations}\label{vortexeq2}
\begin{eqnarray}
(U_0\partial_r+V_0r^{-1}\partial_{\theta})U_0-\frac{V_0^2}{r}+\frac{\partial P_0}{\partial r}-\mathcal{L}U_0
+\frac{U_0}{r^2}+\frac{2}{r^2}\frac{\partial V_0}{\partial \theta}=0,\\
(U_0\partial_r+V_0r^{-1}\partial_{\theta})V_0+\frac{U_0V_0}{r}+r^{-1}\frac{\partial P_0}{\partial \theta}-\mathcal{L}V_0+\frac{V_0}{r^2}-\frac{2}{r^2}\frac{\partial U_0}{\partial \theta}=0,\\
(U_0\partial_r+V_0r^{-1}\partial_{\theta})W_0-4-\mathcal{L}W_0=0,\\
\frac{\partial U_0}{\partial r}+\frac{U_0}{r}+\frac{1}{r}\frac{\partial V_0}{\partial \theta}=0,
\end{eqnarray}
\end{subequations}
%[change $u,v,w$ to $U,V,W$]
appear to be decoupled from the wave component. 
%\hugh{Again, should the 4 in (4.18c) go away on condition or axial periodicity?}\xuerao{This comes from uniform body force in 2.1a? [yes we need this term]}
However, there is indeed a feedback mechanism through the boundary condition
\begin{eqnarray}
U_0=0,\qquad V_0=\mathscr{V}(\theta),\qquad W_0=0\label{BCvortex}
\end{eqnarray}
at $r=1$, where $\mathscr{V}(\theta)$ depends on the wave pressure at the wall.
The emergence of the azimuthal slip velocity is due to the  singular behaviour of the wave, which amplifies the Reynolds stress within the critical layer.

Within the near-wall critical layer we switch the radial coordinate to  $Y=Re^{1/3}(1-r)$. 
%Note that the assumption $\mathscr{R}=O(1)$ implies $\epsilon \ll O(Re^{-1/3})$, and hence the wavy-wall layer lies between the critical layer and the pipe wall.
%(\ref{waveeq})
After consideration, the self-consistent near-wall critical-layer expansions are obtained as
\begin{subequations}\label{CLexp}
\begin{alignat}{3}
u_1&=-Re^{-1/3}&U_{c1}(Y,\theta)+\cdots, \quad  &v_1=&V_{c1}(Y,\theta)+\cdots,\\
w_1&=&W_{c1}(Y,\theta)+\cdots,            \quad &p_1=Re^{-1/3}&P_{c1}(Y,\theta)+\cdots,\\
v_0&=(\ln Re)^{-1}&V_{c0}(Y,\theta)+\cdots, \quad &w_0=Re^{-1/3}&\gamma(\theta)Y+\cdots,\\
\end{alignat}
\end{subequations}
and $u_0=O(Re^{-1/3})$.
Here $\gamma=-(\partial_r W_0)|_{r=1}$. 
%Also in the wall layer $w_0=R^{-1/3}\gamma(\theta) Y+\cdots$
Substituting (\ref{CLexp}) into (\ref{waveeq}) gives the leading order equations
\begin{subequations}\label{CLeq}
\begin{eqnarray}
\partial_Y P_{c1}=0,\label{CLeqY}\\
(\ci\alpha \gamma Y-\partial_Y^2)V_{c1}+\partial_{\theta}P_{c1}=0,\label{CLeqT}\\
(\ci\alpha \gamma Y-\partial_Y^2)W_{c1}+\gamma U_{c1}+\gamma'YV_{c1}+\ci\alpha P_{c1}=0,\label{CLeqZ}\\
\partial_YU_{c1}+\partial_{\theta}V_{c1}+\ci\alpha W_{c1}=0.\label{CLeqC}
\end{eqnarray}
\end{subequations}
Here, the prime denotes ordinary differentiation with respect to $\theta$.
At $Y=0$, we impose the wavy-wall boundary conditions
\begin{eqnarray}
U_{c1}=V_{c1}=0,\qquad \partial_YU_{c1}=-\ci\alpha\gamma.\label{BCasymp}
\end{eqnarray}
%\textcolor{red}{we do not need minus sign[Do you mean $\partial_YU_{c1}=i\alpha\gamma?$][yes, see (4.15)][$\partial_YU_{c1}=\partial_ru_1=-\mathcal{U}=-\ci\alpha\gamma$][Near the wall we have same equations as planer case. I assumed $\hat{f}=1$ as you mentioned but actually $\hat{f}=-1$][see the planer notes][as we observed in the linear case this sign change only modify phase so the solutions remain ok][if $\hat f=-1$, 2.2 should be $r=1-2\epsilon \cos(2\pi z/L)$]}[Im comparing with section 3.3 of PFnotesNonlin. Planer version is used, but $\hat{f}$ used here has opposite sign to the pipe case. Look section 4.5. Everything there uses planer results.][In short, minus sign here is ok. We need to flip the sign of the forcing term in Appendix. So you have minus sign in RHS of (4.23). But it does not change solution as sign of $P_{c1}$ does not affect slip velocity (4.27). Do you agree][Yes, I agree][I do not have time to check the equations but I trust you, you already modified equations I cannot check, so anyway clean up the relevant parts]

It follows from (\ref{CLeqY}) that $P_{c1}$ is a function of $\theta$ only. After manipulating the remaining wave equations (see Appendix A), we can show that $P_{c1}$ satisfies the ordinary differential equation
\begin{eqnarray}
P_{c1}''-\frac{3 \gamma' P_{c1}'}{2\gamma}-\alpha^2P_{c1}=-3(\ci\alpha \gamma)^{5/3} \mathscr{A}\label{ODEP}
\end{eqnarray}
and that the velocity components satisfy the asymptotic property
\begin{eqnarray}
U_{c1}\sim -\frac{1}{\ci\alpha \gamma}(P_{c1}''-\frac{2\gamma'P_{c1}'}{\gamma}-\alpha^2P_{c1}),\qquad
V_{c1}\sim -\frac{P_{c1}'}{\ci\alpha \gamma}\frac{1}{Y}\label{UVlargeY}
\end{eqnarray}
as $Y\rightarrow \infty$.
The slip velocity $\mathscr{V}(\theta)$ can be found from the leading order part of (\ref{VVV}),
\begin{eqnarray}
(\ln Re)^{-1}Re^{2/3}\partial_Y^2V_{c0}=Re^2\epsilon^2\{\partial_Y(U_{c1}V^{\dagger}_{c1})+\partial_{\theta}(V_{c1}V^{\dagger}_{c1})\}+\text{c.c.},
\end{eqnarray}
where both sides balance because $\mathscr{R}=O(1)$. The asymptotic behaviour (\ref{UVlargeY}) implies
\begin{eqnarray}
V_{c0}\sim  -\frac{\mathscr{R}}{\alpha^2\gamma^2}\{\alpha^2(|P_{c1}|^2)'+(|P_{c1}'|^2)'\}\ln Y\label{VVVV}
\end{eqnarray}
as $Y\rightarrow \infty$. The logarithmic term can be written as
$\ln Y=\frac{1}{3}\ln Re+\ln (1-r)$, where the second term drops at leading order. 
Hence matching the slip velocity (\ref{VVVV}) with the bulk flow requires us to set
\begin{eqnarray}
\mathscr{V}(\theta)=-\frac{\mathscr{R}}{3\alpha^2\gamma^2}\{\alpha^2(|P_{c1}|^2)'+(|P_{c1}'|^2)'\}.\label{slipBC}
\end{eqnarray}

The leading order problem (\ref{vortexeq2}), (\ref{BCvortex}), (\ref{ODEP}), and (\ref{slipBC}) are solved computationally using
an iterative method similar to that employed by \cite{blackburn2013}. 
We first replace the operator $(U_0\partial_r+V_0r^{-1}\partial_{\theta})$ in (\ref{vortexeq2}) by $(\partial_T+U_0\partial_r+V_0r^{-1}\partial_{\theta})$ to enable the integration of the equations in the fictitious time $T$. 
The procedures (i--iv) below are repeated until the $L^2$ norm of the difference between the new and old $\gamma$ becomes smaller than $10^{-6}$.
\begin{enumerate}
\item ~Assume $\gamma$ is given and solve the pressure equation (\ref{ODEP}).

\item ~Find the slip velocity $\mathscr{V}(\theta)$ by (\ref{slipBC}). 

\item ~Integrate (\ref{vortexeq2}) in $T$ until the solution settles to a steady state.

\item ~Update $\gamma$ using the converged $W_0$.
\end{enumerate}
The time integration is performed using Semtex.

%[Check above][checked]
%** We omitted the terms of 1/ln R relative size
%Here 
%\begin{eqnarray}
%\gamma(\theta)=-(\partial_rw_0)|_{r=1}
%\end{eqnarray}
%and usually this is positive.

%\subsection{The influence of wall undulations on vortex-Rayleigh wave interaction states}

%Use the quasi-linear approach of SDKH26. Only APR. Use PK07. See SD25.

%%%%%%%%%%%%%%%%%%%%%%%%%%%%%%%%%%%%%%%%%%%%%%%%%%%%%%%%%%%%%%%%%%%%%%%%%%%%%%%%%
\section{Numerical results for the reduced problems}
\label{sec.reduce}

Section~\ref{sec.steady} compares the steady ECS of the full \NavSto\ equations obtained in \S\,\ref{sec.dns} with their approximations using the methods proposed in \S\,\ref{sec.deriv}. 
Then \S\,\ref{sec.tw} seeks a different type of solution, by continuing a travelling wave branch from the smooth pipe flow limit. The latter computation is carried out by formulating a generalised version of the APR that includes both the wall-induced wave and the Rayleigh wave.

%===============================================================================
\subsection{The steady solutions arising from the wall undulation}
\label{sec.steady}

\begin{figure}
    \centering
%    \subfigure{\label{fig.Cpr5e3}
%    \includegraphics[height=5cm]{JFMfig/Cpr5e3.jpg}}
%    \put(-170,130){(\textit{a})}
%        \subfigure{\label{fig.Cpr5e32}
    \includegraphics[width=8cm]{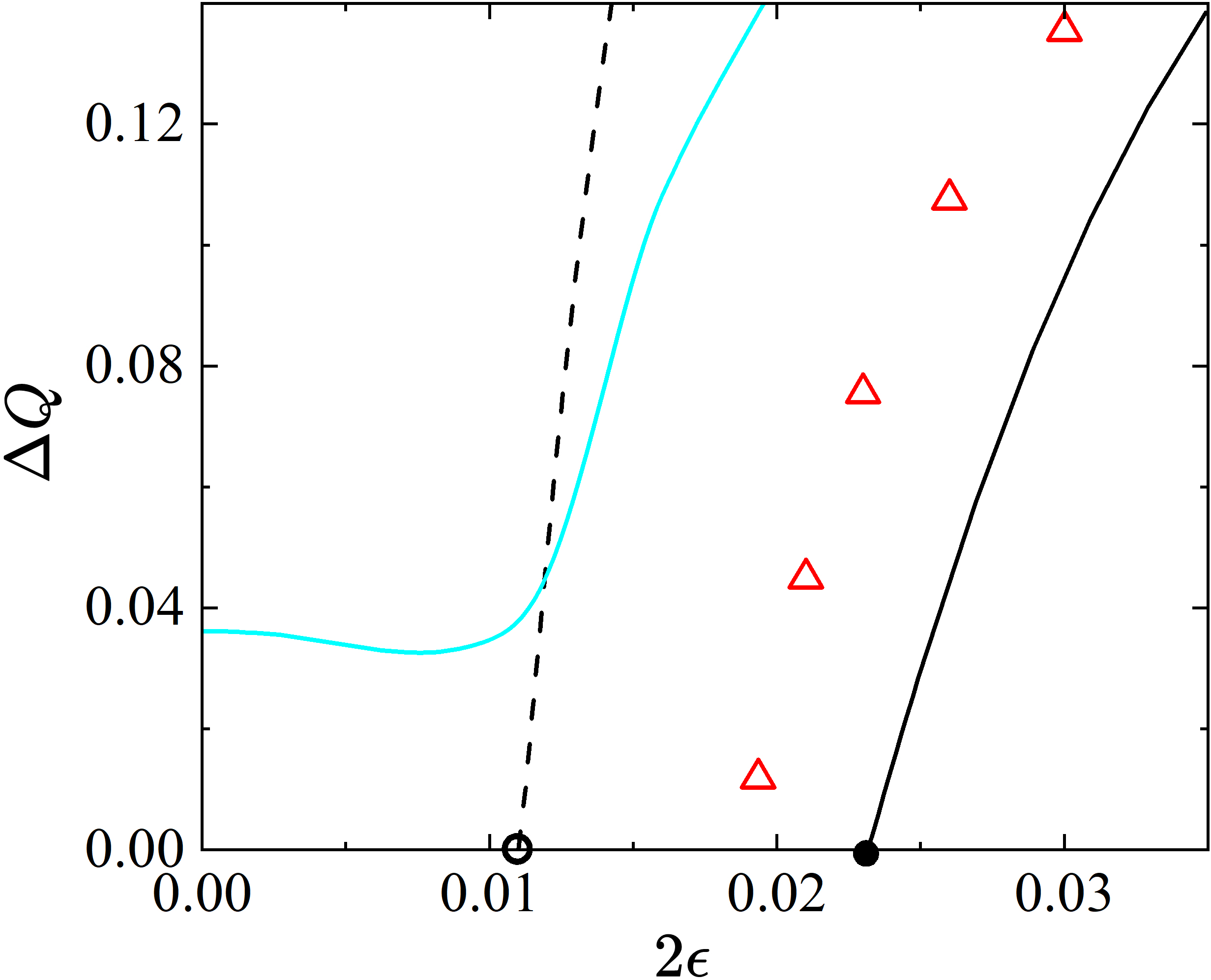}
    \put(-210,180){(\textit{a})}
    \vspace{10pt}\\
    \hspace{4pt}
        \includegraphics[width=8.2cm]{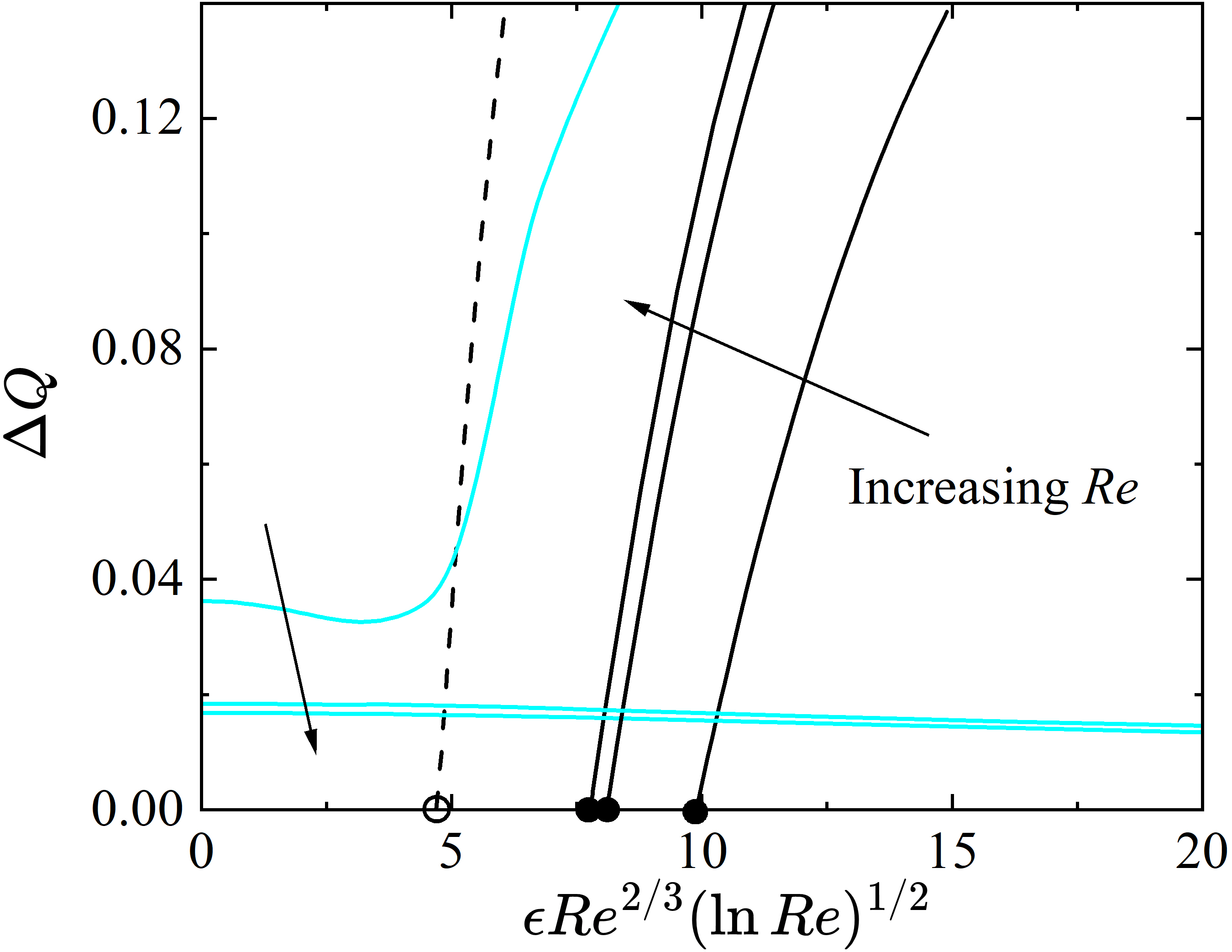}
    \put(-215,175){(\textit{b})}
%    }    
    \caption{Bifurcation diagrams in terms of the flux deviation $\Delta Q$.  The red triangles, black solid lines, and black dashed lines are the steady 3-fold symmetric solutions computed using DNS, APR, and the leading order asymptotically reduced problem, respectively. 
    The bifurcation points for the APR and the asymptotic solutions are indicated by the black filled and open circles, respectively.
    %
    %\protect\hugh{Xuerao: the circles need to be larger. Also, please change $\sqrt{\ln Re}\to(\ln Re)^{1/2.}$}
    %
    %\textcolor{red}{[add them]}
    %
    The cyan solid lines are the time periodic APR solution computed by continuation from the smooth pipe case ($2\epsilon=0$). 
    (\textit{a}) Diagram at $Re=5000$. 
    (\textit{b}) Diagram with $\mathscr{R}^{1/2}$ as the horizontal axis. The APR results (solid lines) are computed at $Re=5000,5\times 10^4$, and $10^5$. %\textcolor{red}{bigger images please not needed to place side by side}
    %
    %
    %Energy at different wall amplitude at $Re=5000$. Black dashed line with open circles denotes the asymptotic results. Black solid circle denotes the hybrid result. %[are they all having 3 fold sym?][No, now using the full circle results, 3-fold result is calculating][Crosses are from new version hybrid code.][Red dashed line is case with travelling wave, is the trend correct?]
    %[ok lets just use delta Q, remove A. Is it possible to continue black dashed?][ok][Change red dashed to cyan dashed]
    %[No cyan solid, it is APR]
    }
    \label{fig:Cpr5e3}
\end{figure}

Figure~\ref{fig:Cpr5e3}\,(\textit{a}) shows 
the bifurcation diagram at $Re=5000$.
The black solid curve is the numerical solution of the APR system given in \S\,\ref{sec.apr}. 
Near the neutral point (black filled circle), the first solution is obtained by using the neutral eigenmode as the initial guess for the \NR\ iterations. The solution branch is then traced by gradually varying $2\epsilon$, using the converged solution at each step as the initial condition for the next computation. 
Note that the neutral point differs slightly from that computed by \cite{he2026streaky}. 
This is because only radial diffusion is retained in the wave equation in the latter paper. 
The discrepancy is barely discernible in the figure, and the two points agree perfectly when the same viscous terms are used.

The red triangles represent the DNS results, which are identical to those shown in figure~\ref{fig:5e3}\,(\textit{b}). 
Overall, good agreement between APR and DNS is observed in the bifurcation diagram. 
The asymptotic prediction, shown by the dashed line, still captures the qualitative trend of the DNS results, although its quantitative agreement is not as good as that of the APR. 
This prediction is made by numerically solving the leading order problem using the recipe provided at the end of \S\,\ref{sec.asym}. 
As expected, the bifurcation point agrees with the neutral point obtained by \cite{2021Poiseuille}. 

In figure~\ref{fig:Cpr5e3}\,(\textit{b}), we switch the abscissa of the bifurcation diagram to the rescaled wall amplitude $\epsilon Re^{2/3}(\ln Re)^{1/2}$. 
This variable is simply $\mathscr{R}^{1/2}$, according to (\ref{RRR}). 
Since the asymptotic prediction depends on $Re$ and $\epsilon$ only through the combined parameter $\mathscr{R}$, there is only one dashed curve in the figure.
The solid curves again show the APR results, and this time we have added solutions for two higher values of $Re$. 
With increasing $Re$, the APR results approach towards the dashed line very slowly; this is partially because the leading order analysis neglects terms of relative order $O(1/\ln Re)$ to derive the slip velocity (\ref{slipBC}). 
We further remark that the convergence of the iterative method described in section 4.3 is much slower than that of the Newton-based APR code.

\begin{figure}
    \centering
    \includegraphics[width=0.99\linewidth]{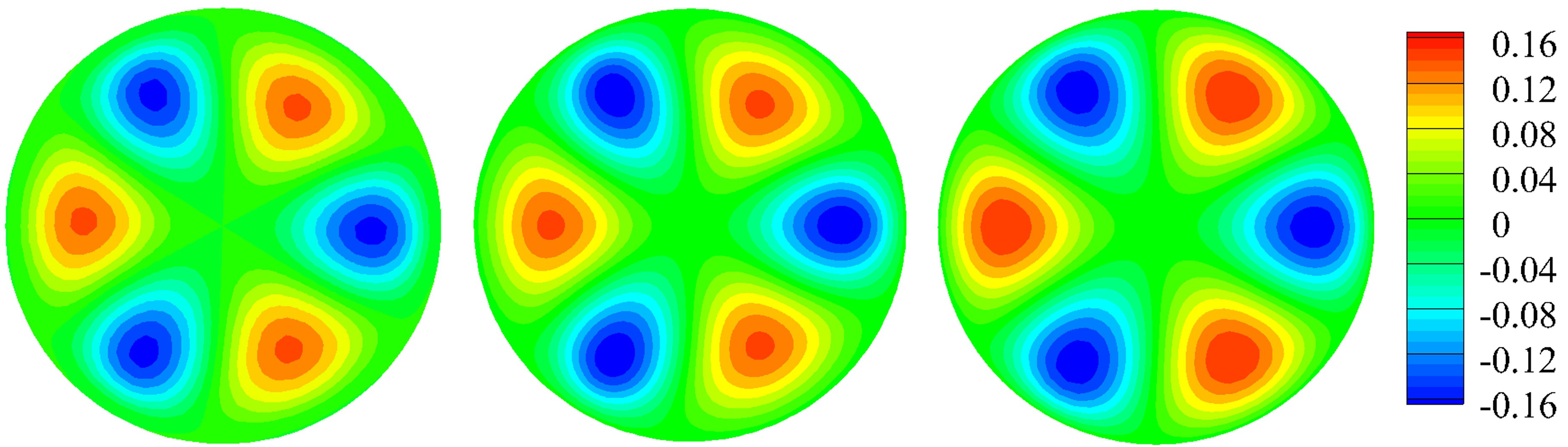}
    \put(-377,95){(\textit{a})}
    \put(-262,95){(\textit{b})}
    \put(-150,95){(\textit{c})}
    \caption{
    Comparison of the axial average of $\tilde{w}$. 
    Colour maps are plotted on disks of radius $1-2\epsilon$.
    Panels (\textit{a--c}) use the steady 3-fold symmetric ECS obtained at $(Re,\Delta Q)=(5000,0.1076)$ by DNS, APR, and the leading order asymptotically reduced problem, respectively.
%$2\epsilon=0.0260,0.0312,0.0133$
    %Here and hereafter, $C_{\text{max}}=0.16$ [put the number in CB, adust figure size, fig 11 is small or fig 12 is large]
    %[why larger than 1 and why negative so strong][we should plot $\tilde{w}$] denotes the maximum absolute value of the physical quantity shown in the colour map.
    %(\textit{a}) DNS (just plot w removed mode 0 at z=0), (\textit{b}) APR (use 'f' and set MaxZ=0) [p only subtracts base flow. Use f, this subtracts mean flow. Azimuthal fluctuation disppear after taking average in z][sorry, I used 'f'] and (\textit{c}) analytical asymptotic solution (plot vortex w removed mode 0). [use same phase as fig15]
}
    \label{fig:zslice}
\end{figure}

\begin{figure}
    \centering
    \includegraphics[width=0.99\linewidth]{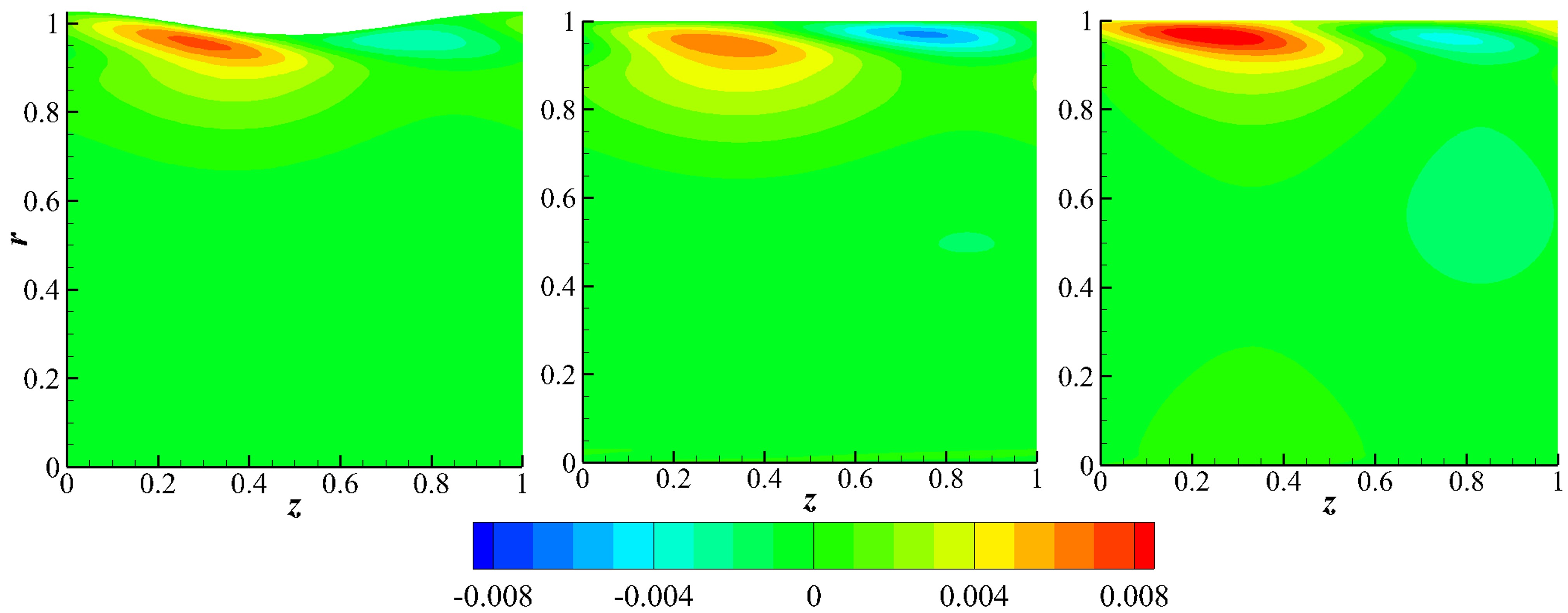}
    \put(-380,145){(\textit{a})}
    \put(-255,145){(\textit{b})}
    \put(-129,145){(\textit{c})}
    \caption{
    Comparison similar to that of figure~\ref{fig:zslice}, but using the azimuthal velocity $v$ at $\theta=\pi/2$. 
%    Comparison of the total azimuthal perturbation velocity. 
    %The parameters are $Re=5000, \Delta Q=0.1076
    %$ ((\textit{a}) $2\epsilon=0.026$ for Semtex; (\textit{b}) $2\epsilon= 0.0312$ for hybrid; (\textit{c}) $2\epsilon=0.0133$ for asymptotic analysis).
    %Here and hereafter, $C_{\text{max}}=8\times10^{-3}$ denotes the maximum absolute value of the physical quantity shown in the colour map. [just put CB in the figure]
%    (\textit{a}) DNS ($C_{\text{max}}=8.03\times10^{-3}$), (\textit{b}) APR ($C_{\text{max}}=9.20\times10^{-3}$) and (\textit{c}) analytical asymptotic solution ($C_{\text{max}}=6.76\times10^{-3}$).
%[so which theta did you select? $\theta=\pi/2?$][Yes, I selected $\theta=\pi/2$, taking $\theta=0$ at the rightmost point of the circle and measuring counterclockwise.]
%[try to use the same CB range]
%[what are $2\epsilon$ you used for the 3 solutions]
}
    \label{fig:thetaslice}
\end{figure}
%All of the ECS mentioned above are steady. 
The flow fields of the ECS obtained using the three different methods are compared in figures~\ref{fig:zslice} and~\ref{fig:thetaslice} at $Re=5000$. 
%The bifurcation diagram clearly shows that, for the same wall amplitude, the predicted values of $\Delta Q$ differ substantially. 
We fix $\Delta Q=0.1076$ for the comparison; this value is taken from the second DNS point from the right in figure~\ref{fig:Cpr5e3}(\textit{a}). Figure~\ref{fig:zslice} shows the axial average of $\tilde{w}$. These fields are representative of the streak structures, and good agreement is observed across all panels. 
Figure~\ref{fig:thetaslice} depicts the azimuthal velocity, from which we can see that the wave structures are concentrated within the near wall critical layer.
This structure is also reflected in the eigenfunction (figure~\ref{fig.efunction}). 
However, the wave amplitudes in the nonlinear solutions are now finite, and the colour-bar ranges indicate that comparable wave amplitudes are required to produce the same flux in all cases. The wavy wall structure is explicitly visible only in panel~(\textit{a}). 
Panel~(\textit{b}) has a flat boundary because the computational domain for the APR is a cylinder of radius unity, with the effect of wall undulation taken into account through the boundary conditions.
In panel~(\textit{c}), the roll-streak part is solved in the same cylindrical domain. The wave part is reconstructed from $P_{c1}$ (see Appendix A).

Figure~\ref{fig:m346} compares the steady solution branches with $m=3$-, 4-, and 6-fold symmetry obtained using the APR at $Re=50\,000$. All branches exhibit similar trends, indicating that the number of streaks has little effect on the flow rate reduction. 
At a similar Reynolds number, \cite{boc2007,saha2015} reported DNS data points, shown by two green circles, that agree well with Nikuradse's turbulent flow  measurements. Clearly, our solutions are not representative of the turbulent state. Rather, they form a separate attractor when the system is bistable, or otherwise represent transient states that may arise during the transition to turbulence.

Computing steady ECS at large $Re$ by DNS is unfortunately not easy, so we omit the corresponding results from the figure. One of the main challenges is the need for long time integration; according to the asymptotic theory, the typical time scale for a trajectory to converge to the ECS is $t=O(Re^{-1})$. Another, more obvious difficulty is the need for high spatial resolution to resolve the near-wall flow structures, whose thickness scales as $O(\epsilon)=O(Re^{-2/3}(\ln Re)^{-1/2})$.

%Add 3,4,5,6?
\begin{figure}
    \centering
    \includegraphics[width=0.7\linewidth]{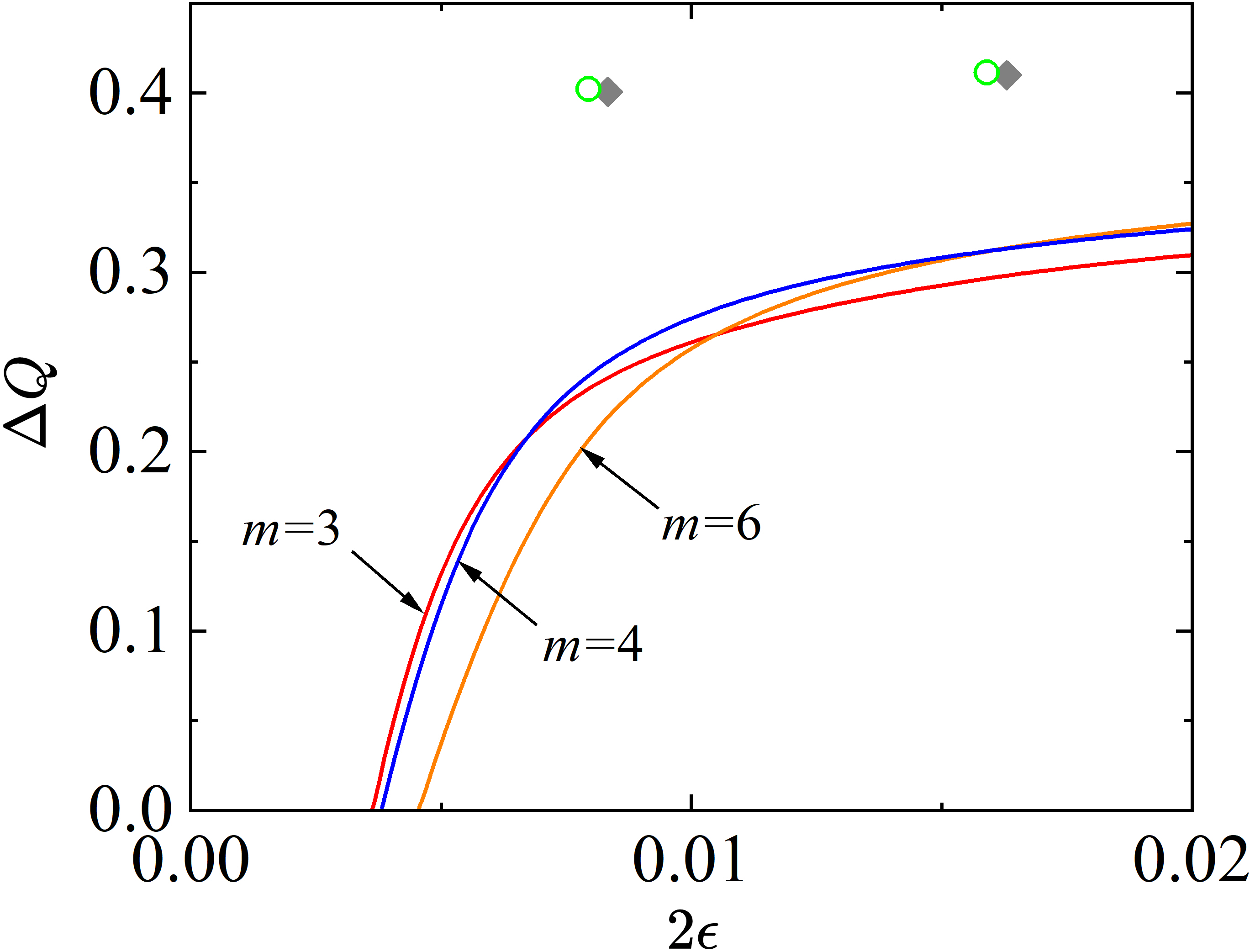}
    \caption{Bifurcation diagram at $Re=50\,000$. The solid curves represent the steady solution branches obtained by the APR. 
    %Flux deviation from  laminar Hagen Poiseuille flow at $m=3,4,6$. 
    The fold symmetry is indicated by arrows.
    %\textcolor{red}{[need to add arrows]}
    The green circles are time averaged values from statistically steady turbulent states at $Re=49\,298$ reported by \cite{boc2007,saha2015}.
    The grey diamonds are the experimental data of \cite{nik33} at the same $Re$.
    %\textcolor{red}{%[add Nikuradse data 30.6, 60? We can find in Saha et al][denoted by diamond][grey diamond, move green circle to front]
    %[fill the grey diamond]}
    %\textcolor{red}{[Can I have solution m=3, say at 0.01][add cyan curve?][for three m?]}
    }
    \label{fig:m346}
\end{figure}

%=============================================================================
\subsection{Continuation from a travelling wave in a smooth pipe}
\label{sec.tw}

As shown by \cite{ozcakir2016} and  \cite{song2025three}, some of the travelling wave ECS in smooth pipes listed in \cite{pringle2009} have a vortex/Rayleigh wave type large-$Re$ limit. 
The influence of wall imperfections on these ECS can be studied using the extended version of the APR.

With the additional Rayleigh-wave component, the flow expression (\ref{APRexp}) is generalised as
\begin{subequations}\label{APRexp2}
\begin{alignat}{3}
u&=Re^{-1}&u_0(r,\theta)+ &\{\epsilon u_1(r,\theta)\ce^{\ci\alpha z}&+u_2(r,\theta)\ce^{\ci\beta(z-ct)}\}&+\text{c.c.},\\
v&=Re^{-1}&v_0(r,\theta)+ &\{\epsilon v_1(r,\theta)\ce^{\ci\alpha z}&+v_2(r,\theta)\ce^{\ci\beta(z-ct)}\}&+\text{c.c.},\\
w&=&w_0(r,\theta)+ &\{
\epsilon w_1(r,\theta)\ce^{\ci\alpha z}&+w_2(r,\theta)\ce^{\ci\beta(z-ct)}
\}&+\text{c.c.},\\
p&=Re^{-2}&p_0(r,\theta)+ &\{\epsilon p_1(r,\theta)\ce^{\ci\alpha z}&+p_2(r,\theta)\ce^{\ci\beta(z-ct)}\}&+\text{c.c.},
\end{alignat}
\end{subequations}
%\xuerao{[should be $e^{i\alpha z}$?][yes]}
%\hugh{Should we be getting rid of the first term of 5.1d?}\textcolor{red}{yes [Xuerao after applying changes could you please comment out related comments otherwise super confusing][ok]}
where the phase speed and the wavenumber of the extra wave are denoted by $c$ and $\beta$, respectively. Clearly, the resulting solution is time periodic.
%the subscript 2 indicates the extra waves. 
%This is time periodic solution
The second wave components are assumed to satisfy
\begin{subequations}\label{waveeq2}
\begin{eqnarray}
\ci\beta (w_0-c)u_2+\partial_rp_2=Re^{-1}(\triangle_{\beta} u_2-r^{-2}u_2-2r^{-2}\partial_{\theta}v_2),\\
\ci\beta (w_0-c)v_2+r^{-1}\partial_{\theta}p_2=Re^{-1}(\triangle_{\beta} v_2-r^{-2}v_2+2r^{-2}\partial_{\theta}u_2),\\
\ci\beta (w_0-c)w_2+u_2\partial_rw_0+v_2r^{-1}\partial_{\theta}w_0+\ci\beta p_2=Re^{-1}\triangle_{\beta} w_2,\\
\partial_r u_2+r^{-1}u_2+r^{-1}\partial_{\theta}v_2+\ci\beta w_2=0,
\end{eqnarray}
\end{subequations}
where $\triangle_{\beta} =\mathcal{L}-\beta^2$, and the boundary conditions 
\begin{eqnarray}
u_2=v_2=\partial_r{u}_{2}=0\label{BC222}
\end{eqnarray}
at $r=1$. 
Note that (\ref{waveeq2}) reduces to the inviscid stability equation (\ie the Rayleigh equation) in the large-$Re$ limit. 
The apparently smooth-wall boundary conditions (\ref{BC222}) should provide a good approximation, 
because travelling waves do not resonate with the stationary,  small amplitude wall undulation.

The feedback from the second wave on the vortex component needs to be taken into account in (\ref{fuv}). The corresponding Reynolds stress has the same form as that of the first wave and is simply added to $f_u$ and $f_v$.
The resultant multi-wave version of the APR system can be solved by further modification of the \NR\ code \citep[see][]{song2026multiscale}. 
The justification of the second-wave part through asymptotic analysis can be done using the standard vortex-Rayleigh wave interaction analysis, which has repeatedly appeared in the literature \citep[e.g.][]{hall2010}. Thus, we only provide the leading order system in Appendix B.

When $2\epsilon=0$, the system discussed above reduces to the APR for the vortex/Rayleigh-wave interaction, which was used in \cite{song2025three} to reproduce the mirror-symmetric solution of \cite{pringle2007}. This solution is the one labelled M1 in \cite{pringle2009}.
The cyan curves in figure~\ref{fig:Cpr5e3} are the solution branches continued from this solution. 
The wavenumber of the Rayleigh wave is slightly changed from $\beta=1.44$, used in \cite{pringle2007} and \cite{song2025three}, to $\beta=\pi/2$; the reason for this will become evident shortly. 
%the convenient value $\beta=\pi/2$ is chosen; this value is close to . 
%
%and satisfies $\beta=\alpha/4$. 
At $Re=5000$, the solution seems to feel the effect of wall undulation strongly even before reaching the neutral point (panel \textit{a}). However, at sufficiently large $Re$, this sensitivity disappears (panel \textit{b}). 

The solution branches asymptotically converge at $Re=O(10^4)$. 
Unfortunately, direct comparison of the APR solutions with the full \NavSto\ results is not possible, except in the smooth-pipe case. According to \cite{song2025three}, the APR at $Re=5000$ produces an error of around 20\% in the estimated flux deviation. 
At $Re=O(10^4)$, the error reduces to less than 5\%. 

\begin{figure}
    \centering
    \includegraphics[width=0.8\linewidth]{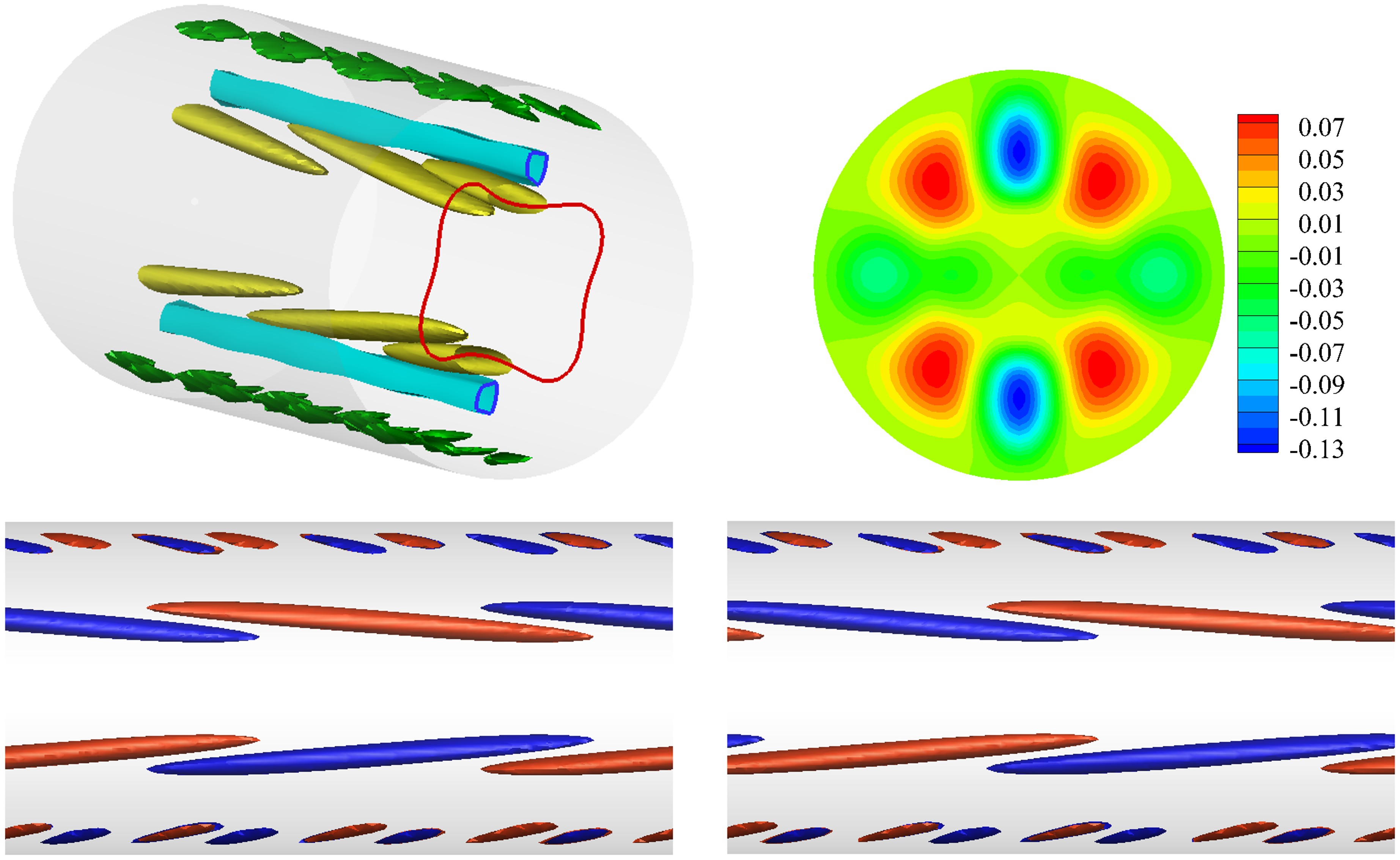}
    \put(-320,165){(\textit{a})}
    \put(-137,165){(\textit{b})}
    \put(-320,75){(\textit{c})}
    \put(-160,75){(\textit{d})}
    \caption{Snapshots of the time periodic solution shown in figure~\ref{fig:Cpr5e3}\,(\textit{a}) at $2\epsilon=0.01$.
    (\textit{a}) The green and yellow isosurfaces indicate $|v|=0.005$ for the wall-induced wave and the Rayleigh wave, respectively. The light blue isosurface represents $\tilde{w}=-0.12$. The red line in the front marks the $w=0.7$ contour. 
    (\textit{b}) Axial average of $\tilde{w}$,  formatted as in figure~\ref{fig:zslice}. (\textit{c}) The same flow field as in panel (\textit{a}), but with positive and negative values of $v$  distinguished by red and blue surfaces, respectively. (\textit{d}) The flow field one time unit after the snapshot shown in panel (\textit{c}). 
    %
    %Flow visualisation for cyan solution at $2\epsilon=0.01, Re=5000$. Isosurfaces are azimuthal velocity at $\pm 0.005$. 
    %[(\textit{c}) $Cx=0$; (\textit{d}) $Cx=\pi/2$][Im confused I think your domain is 1/4 of full length][radius is 1, streamwise length is 4][you only have one wavelength for outer wave. there must be 4][send me FLOWql .. you modified Mayavi part. There are 2 places Cz appear. Both changed to zBn2?][just modified one..][add blue red contour in (\textit{a})][red blue in front slice?][yes][put color like this or just contour line?][contours of tildew and w, same as fig 3 .. try to put streak isosurface, just want to see if it looks good][what is c of the solution? If unsure just send the solution file to me][put isosurface for tildew or w, I put $w=0.85$][use similar format as fig 3, just plot isosurface of tildew][plot isosurface for $\tilde w=-0.12$, if plot positive one, this will cover the yellow structure][ok, is there blue contour? If not visible change to more blueish one][how much shifted in (\textit{d})][pi/2][try phase=-1.1, this corresponds to t=1][so blue contour is $\tilde w=-0.12$? yes Change light blue to usual blue, also fig 3][w=0.7, then around this curve you have yellow surface][Is this blue and contour ok?]
    %[no for wtilde surface colour was fine, just change the colour of contour]
    }
    \label{fig:M1}
\end{figure}
Figure~\ref{fig:M1} illustrates the flow field of the solution at $2\epsilon=0.01$. 
Panel~(\textit{a}) is a three-dimensional snapshot similar to figure~\ref{fig.efunction}. 
The azimuthal location where the low speed streak (light blue) emerges is synchronised with those of the wall induced wave (green) and the Rayleigh wave (yellow). 
The streak structure is also visualised by the axial average of $\tilde{w}$ in panel~(\textit{b}). 

Recall that the total streamwise velocity $w$ is the sum of its azimuthal average and $\tilde{w}$. 
The red contour indicates the location where $w=c\approx 0.701$. 
The emergence of the yellow isosurface near this location is consistent with previous observations of travelling wave ECS \citep[see][and the related studies cited in \S\,\ref{sec.intro}]{ozcakir2016}, in which the Rayleigh wave is amplified around the critical level (see Appendix B).

Panel~(\textit{c}) is a sideview of panel~(\textit{a}), with only the wave isosurfaces retained. 
Red and blue indicate positive and negative azimuthal velocities, respectively, and reveal a sinusoidal variation of the flow structure. The axial period of the flow field is 4, which is also the fundamental period of the Rayleigh wave. 
Since $\beta=\upi/2=\alpha/4$, there are four identical copies of the wall-induced wave within the domain. 
If $\beta/\alpha$ were irrational, the flow structure would become quasi-periodic in the streamwise direction; hence $\beta$ has been adjusted. 

Advancing $t$ by one time unit gives the flow field shown in panel~(\textit{d}). 
%and (\textit{d}) compare the snapshots at $t=0$ and 1.
The wall induced waves are stationary, so they remain unchanged from panel~(\textit{c}). 
As mentioned earlier, the Rayleigh wave has a phase speed of $c\approx 0.701$, so the corresponding isosurfaces shift to the right by this amount. 
When this wave travels through one-quarter of the domain, the same flow field is recovered. 
Therefore, the time period of the solution is $(2\upi/\beta c)/4\approx1.43$.

\section{Conclusions and discussion}
\label{sec.concl}

We have computed ECS and their approximations in pipe flows with axisymmetric wall corrugations. Approximate computations of ECS are also performed using the APR, which remarkably requires no tuning parameters obtained from DNS.

The main focus is on steady ECS featuring streaks, which emerge from the non-axisymmetric linear instability identified by \cite{2011Stability}. 
The linear stability analysis is extended to cover a wider range of parameters. In the parameter plane spanned by the Reynolds number and corrugation amplitude, the lower and upper neutral curves emanate from the critical point at 
$Re\approx 2279.5$. 
{The stabilisation of the streak type instability at large wall undulation is found in this paper for the first time.}
While {a large-Reynolds-number} asymptotic analysis is possible for the lower branch \citep{2021Poiseuille}, it remains unclear whether the upper branch admits a well defined asymptotic limit. A key assumption that simplifies the analysis of the lower branch is that the corrugation amplitude is asymptotically small. 
%This assumption does not appear to hold for the upper branch, making its asymptotic analysis inherently challenging. 

The first parameter study is conducted by DNS at 
$Re=3000$, slightly above the onset of linear instability. The bifurcations from the lower and upper neutral points are supercritical, and the resultant ECS inherit the azimuthal fold symmetries of the corresponding linear neutral modes. 
All DNS runs at this Reynolds number converge to steady ECS, indicating that they are stable. 
At $Re=5000$ a similar scenario is observed near the bifurcation points. However, in the middle of the unstable parameter region, the DNS do not settle into steady states. {Increasing the corrugation amplitude from the lower branch neutral point leads to a symmetry breaking bifurcation of the steady ECS, in which the azimuthal fold symmetry is lost. A further increase of the corrugation amplitude leads to a chaotic state that inherits the asymmetric flow structure.}
%The typical statistically steady states reached are chaotic and exhibit no azimuthal fold symmetry. 
 
For larger Reynolds numbers, a similar systematic parameter study by DNS becomes challenging. Nevertheless, approximations of the steady ECS near the lower neutral curve can be  readily obtained using the APR in \S\,\ref{sec.apr}, which extends the linear APR developed in \cite{he2026streaky} for finite amplitude perturbations. 
The underlying foundation of this approach is a nonlinear large Reynolds number asymptotic analysis in \S\,\ref{sec.asym}. At $Re=5000$, both the APR and the leading order asymptotic solutions provide qualitatively good predictions of the DNS results, with the former giving better quantitative agreement.

The effects of wall undulations on the travelling wave solutions previously identified in smooth pipes are also investigated. 
The ECS selected as a representative example is 
the mirror-symmetric travelling wave solution originally found by \cite{pringle2007} and later reproduced using the vortex/Rayleigh wave interaction type APR by \cite{song2025three}. 
The APR incorporating both the Rayleigh wave and the wall-induced wave revealed that the introduction of wall undulation transforms the travelling wave into a time periodic solution. Apparently, this solution branch is disconnected from the steady solution branch emerging from the linear instability.

The non-axisymmetric linear instability and the associated ECS open up transition pathways that do not exist in a smooth pipe. 
An example is the transition to the asymmetric chaotic state identified by \cite{he2026Asymmetric}.
%The steady states studied in this paper play an important role in generating  
This transition scenario consists of two steps and is relevant when the initial perturbation is weak; the linear instability first amplifies the fold symmetric ECS, followed by an azimuthal subharmonic instability that breaks the mean flow symmetry. The asymmetric chaotic state has distinct properties from the regular turbulent state, and both states are stable for the parameter values studied by \cite{he2026Asymmetric}. 
A further finite amplitude perturbation appears necessary to trigger the transition from the asymmetric chaotic state to regular turbulence. 

A natural question here is whether a small but finite amplitude perturbation to the base flow can directly trigger transition to turbulence. The answer appears to be yes, as the ECS found in a smooth pipe persists in the presence of wall imperfections. Theoretically, transition occurs when the finite-amplitude streak introduced becomes unstable to Rayleigh waves. This mechanism is well established as a route to turbulence in smooth-wall shear flows \citep{wang2007,Deguchi_Hall_2016}. 
A systematic investigation of this transition route would require computing time-periodic ECS using Newton's method, which is beyond the scope of the present work. 

Interestingly, according to the asymptotic analysis, the amplitude of the streak generated by the steady ECS is large enough to generate Rayleigh waves. 
The associated streak stability problem is analogous to the secondary instability in boundary-layer transition \citep{li1995}, which may or may not occur depending on the parameter values. 
If the linear instability saturates into an ECS that is itself unstable to Rayleigh waves, this would imply that an infinitesimally small perturbation is enough to trigger a transition to regular turbulence. 

Even when restricted to a simple pipe flow with axial corrugations, the full understanding of transition is far from complete. 
In particular, it should be noted that our study considers a fixed flow configuration in which the corrugation wavelength is equal to the mean pipe radius. The effects of the corrugation wavelength and wall shape on ECS warrant further investigation. 
Transition in rough wall pipe flow problem, which is of greater practical importance, is an order of magnitude more challenging. 
%Following the latter study, a corrugation wavelength equal to the pipe radius is chosen. The same axial periodicity is imposed on the flow for most of the computations.
Here, we only remark that more complicated surface geometries can, in principle, be accommodated within the asymptotic approach, provided that the roughness amplitude is small. This possibility has been suggested for linear instability by \cite{2021Poiseuille}, although its nonlinear extension requires further work.

\backsection[Acknowledgements]{
The authors gratefully acknowledge computational resources provided through Monash eResearch capabilities, including M3 and NCI. 
}

\backsection[Funding]{This research was supported by Australian Research Council Discovery Project DP220103439.}

\backsection[Declaration of Interests]{
The authors report no conflict of interest.
}

\appendix

%%%%%%%%%%%%%%%%%%%%%%%%%%%%%%%%%%%%%%%%%%%%%%%%%%%%%%%%%%%%%%%%%%%%%%%%%%%
\section{Pressure equation for VWI}

To simplify the notation, in this section we omit the subscript $c1$ in (\ref{CLeq}). 
We first note that (\ref{CLeqT}), (\ref{CLeqZ}), and (\ref{CLeqC}) can be combined as
\begin{eqnarray}
-(\ci\alpha \gamma Y-\partial_Y^2)U_Y+\ci\alpha (\gamma U+2\gamma'Y V)=\alpha^2P-P''.\label{CLeqTLC}
\end{eqnarray}
Here, the subscripts $Y$ denotes partial differentiation with respect to $Y$, while a prime is used for ordinary differentiation with respect to $\theta$. 
Differentiating (\ref{CLeqTLC}) by $Y$, we obtain
\begin{eqnarray}
-(\ci\alpha \gamma Y-\partial_Y^2)U_{YY}+2\ci\alpha \gamma'(Y V)_Y=0.\label{CLeqTLC2}
\end{eqnarray}
As we shall see shortly, these equations simplify the subsequent algebraic procedure.

Using the new variable $\eta=(\ci\alpha \gamma)^{1/3}Y$ we can simplify (\ref{CLeqT}) as
\begin{eqnarray}
(\ci\alpha\gamma)^{2/3}(\partial_{\eta}^2-\eta)V=P'
\end{eqnarray}
and solve it for $V$:
\begin{eqnarray}
V=\frac{P'}{(\ci\alpha \gamma)^{2/3}}S(\eta).\label{AppendV}
\end{eqnarray}
Here $S(\eta)$ is Scorer's function, which satisfies $S_{\eta\eta}-\eta S=1$ with $S=0$ at $\eta=0$ and $S\rightarrow -1/\eta$ as $\eta \rightarrow \infty$. The subscript $\eta$ represents partial differentiation with respect to $\eta$. 

In terms of $\eta$, the equation (\ref{CLeqTLC2}) also simplifies as
\begin{eqnarray}
(\partial_{\eta}^2-\eta)U_{\eta\eta}=-\frac{2\ci\alpha \gamma'P'}{(\ci\alpha \gamma)^{2}}(\eta S)_{\eta}.
\end{eqnarray}
The particular solution for $U_{\eta\eta}$ can be expressed by using $S$, while the 
homogeneous solution that does not grow exponentially as $Y\rightarrow \infty$ is given by the Airy function.
Evaluating
\begin{eqnarray}
U_{\eta}=-\frac{2\ci\alpha \gamma'P'}{4(\ci\alpha \gamma)^{2}}S_{\eta\eta\eta}(\eta)+C\int^{\infty}_{\eta}\text{Ai}(\zeta)\cd\zeta\label{Ueta}
\end{eqnarray}
at $\eta=0$, the unknown constant $C$ can be found as $C=-3(\ci\alpha \gamma)^{2/3}$. 
Note that $U_{\eta}= -(\ci\alpha \gamma)^{2/3}$ %\xuerao{[should be $U_{\eta}= -(\ci\alpha \gamma)^{2/3}$? so the sign of C, the last term of A7, 4.23 changed? ][see the red comment][So I changed the the sign of $U_{\eta}$, C, last term of A7 and 4.23, right?]} 
at $\eta=0$ (see (\ref{BCasymp})), and that $\int^{\infty}_{0}\text{Ai}(\zeta)\cd\zeta=1/3$. Integrating (\ref{Ueta}) and imposing $U=0$ at $\eta=0$, we obtain
\begin{eqnarray}
U=-\frac{2\ci\alpha \gamma'P'}{4(\ci\alpha \gamma)^{2}}(S_{\eta\eta}(\eta)-1)-3(\ci\alpha \gamma)^{2/3}\int^{\eta}_0\int^{\infty}_{\xi}\text{Ai}(\zeta)\cd\zeta \cd\xi.
\end{eqnarray}
From the solutions for $U$ and $V$ above, the far-field limit (\ref{UVlargeY}) can be readily found by using the asymptotic behaviour of $S$ and the well-known formula
\begin{eqnarray}
\int^{\eta}_0\int^{\infty}_{\xi}\text{Ai}(\zeta)\cd\zeta \cd\xi=\eta\int_{\eta}^{\infty}\text{Ai}(\zeta)\cd\zeta+\frac{\cd\text{Ai}}{\cd\eta}-\mathscr{A}.
\end{eqnarray}
{Here $\mathscr{A}$ is the constant defined just below (\ref{RRRR}).}

%\hugh{Might be well-known, but please say what $\mathscr{A}$ is --- it gets used in (4.23).  If a constant, supply value.}\textcolor{red}{we can say its defined below (3.2)}

To find the pressure ordinary differential equation, we combine the $\eta$-form of (\ref{CLeqTLC}) with (\ref{AppendV}):
\begin{eqnarray}
(\ci\alpha \gamma )\{U-(\eta-\partial_{\eta}^2)U_{\eta}\}+ \frac{2\gamma' }{ \gamma}\eta S P'=\alpha^2P-P''.
\end{eqnarray}
Evaluation of this equation at $\eta=0$ results in  (\ref{ODEP}). Some algebra is required, using identities for $S$, such as $S_{\eta\eta\eta\eta\eta}-\eta S_{\eta\eta\eta}-3S_{\eta\eta}=0$.
\section{Vortex-wave interaction incorporating Rayleigh and wall induced waves}

In the large-$Re$ asymptotic limit, the second wave in (\ref{APRexp2}) expands as
\begin{eqnarray}
~[u_2,v_2,w_2,p_2]=Re^{-7/6}[U_2,V_2,W_2,P_2](r,\theta)+\cdots.
\end{eqnarray}
Substituting this expansion into (\ref{waveeq2}) and retaining the leading order yields the Rayleigh equation
\begin{eqnarray}\label{Rayleigh}
\partial_r\left(\frac{r\partial_rP_2}{(W_0-c)^2}\right)+ \partial_{\theta}\left(\frac{\partial_{\theta}P_2}{r(W_0-c)^2}\right)-\beta^2\frac{rP_2}{(W_0-c)^2}
%[\frac{r\alpha^2P_1}{W_0^2}]
=0.
\end{eqnarray}
When $c$ is real, (\ref{Rayleigh}) becomes singular at the critical level $r=r_c(\theta)$, where $W_0-c$ vanishes. Nevertheless, the equation can be solved by imposing an appropriate jump condition across this level \citep[see][]{deguchi2019}. 

A critical layer of thickness $O(Re^{-1/3})$ surrounds the critical level. The analysis within this layer is identical to that for the usual vortex/Rayleigh wave interaction theory 
\citep[see][]{hall2010,ozcakir2016,song2025three}. 
As a result, the jump conditions  
\begin{subequations}\label{jumps}
\begin{eqnarray}
\frac{r_c'}{r_c}\left [\frac{\partial V_0}{\partial r}\right ]^{r_c+}_{r_c-}
=\left [\frac{\partial U_0}{\partial r}\right ]^{r_c+}_{r_c-}
=\frac{r_c'}{r_c}J(\theta),\qquad [P_0 ]^{r_c+}_{r_c-}=K(\theta),
\end{eqnarray}
must be incorporated into the leading order problem (\ref{vortexeq2}), (\ref{BCvortex}), (\ref{ODEP}), and (\ref{slipBC}). 
Here
\begin{eqnarray}
J(\theta)=\frac{C}{\lambda^{5/3}B^5r_c^3}\left \{ \left (-\frac{7}{2}\frac{B'}{B}-\frac{5}{3}\frac{\lambda'}{\lambda}-2\frac{r_c'}{r_c}\right ) \left |\frac{\partial P_2}{\partial \theta}\right |^2 +\frac{\partial}{\partial \theta}\left |\frac{\partial P_2}{\partial \theta}\right |^2\right \},\\
K(\theta)=\frac{C}{\lambda^{5/3}B^5r_c^3}\left (2B-1-\frac{r_c''}{r_c} \right )\left |\frac{\partial P_2}{\partial \theta}\right |^2,
\end{eqnarray}
\end{subequations}
$B(\theta)=1+(r_c'/r_c)^2$, $\lambda(\theta)=(\beta/B)\partial W_0/\partial r|_{r=r_c}$, and
$C=2\upi (2/3)^{2/3}\Gamma(1/3)\approx 12.8454$, where $\Gamma$ is the gamma function.

%The leading order problem (\ref{vortexeq2}), (\ref{BCvortex}), (\ref{ODEP}), and (\ref{slipBC})

\clearpage
\bibliographystyle{jfm}  %  .bst file
\bibliography{Refnl}  % .bib file

\end{document}